\documentclass[onecolumn,journal,noadjust,12pt]{IEEEtran}

\usepackage[margin=1in]{geometry}
\usepackage{amsmath,amssymb,amsthm,mathtools,bbm,bm}
\usepackage{microtype}
\usepackage{enumitem}
\usepackage{xcolor}
\usepackage[colorlinks=true,linkcolor=blue,citecolor=red,urlcolor=blue]{hyperref}
\usepackage [autostyle, english = american]{csquotes}
\MakeOuterQuote{"}

\newtheorem{theorem}{Theorem}
\newtheorem{lemma}{Lemma}
\newtheorem{proposition}{Proposition}
\newtheorem{corollary}{Corollary}
\newtheorem{definition}{Definition}
\newtheorem{remark}{Remark}
\newtheorem{assumption}{Assumption}

\newcommand{\cX}{\mathcal{X}}
\newcommand{\cP}{\mathcal{P}}
\newcommand{\cS}{\mathcal{S}}

\newcommand{\cN}{\mathcal{N}}
\newcommand{\Tr}{\operatorname{Tr}}
\newcommand{\supp}{\operatorname{supp}}
\newcommand{\Var}{\operatorname{Var}}
\newcommand{\E}{\mathbb{E}}
\newcommand{\Prb}{\mathbb{P}}

\newcommand{\dd}{\mathrm{d}}
\newcommand{\one}{\mathbbm{1}}
\newcommand{\R}{\mathbb{R}}
\newcommand{\PhiG}{\Phi}
\newcommand{\phiG}{\varphi}
\newcommand{\cqV}{V_{\mathrm{cq}}}

\newcommand{\costbar}{\overline c}
\newcommand{\norm}[1]{\left\lVert #1\right\rVert}

\title{Communication over Classical--Quantum Channels
under Mean and Variance\\Cost Constraints}

\author{Adeel Mahmood, Aaron B.~Wagner, and Mark M.~Wilde}

\date{}

\begin{document}
\maketitle

\begin{abstract}
We establish matching second-order converse and achievability bounds with an $O(\log n)$
remainder
for classical communication over finite-input, finite-dimensional
memoryless classical--quantum channels under simultaneous mean and
variance constraints on the codeword cost. Over $n$ channel uses, the
expected total cost is at most $n\Gamma$ and its variance is at most
$nV$, where $\Gamma$ and $V$ are fixed. 
The receiver may perform an arbitrary collective measurement. 
Under suitable
regularity conditions, the optimal first-order coding rate equals the constrained Holevo capacity for every fixed
average error probability in $(0,1)$. The optimal second-order term is
characterized by the same scalar Gaussian moment problem as in the
classical mean--variance theorem, with quantum
conditional information variance replacing classical conditional
information variance. 
We establish that the scalar moment problem has a unique minimizing distribution supported on exactly two points whenever the variance allowance is positive and finite. The converse constructs
codeword-indexed binary tests from an arbitrary
stochastic code that preserve average decoding success and have average
acceptance $1/M$ against any fixed reference state, where $M$ is the code
size. For achievability, we partition the message set into two classes
with prescribed proportions and target cost levels. Each class uses a
separate constant-composition payload code, and a header of length
$O(\log n)$ identifies the class to the receiver. 
\end{abstract}

\tableofcontents

\section{Introduction}

\subsection{Background and motivation}

The coding theorems of Holevo~\cite{Holevo98} and Schumacher and
Westmoreland~\cite{SchumacherWestmoreland1997} laid the foundation for classical
communication over quantum channels. For a finite-input, finite-dimensional,
memoryless classical--quantum (c--q) channel, the capacity is equal to the maximum
Holevo information over input distributions, with collective measurements
permitted at the receiver. Ogawa and Nagaoka~\cite{OgawaNagaoka1999} and
Winter~\cite{Winter1999} established the corresponding strong converse.
Holevo also developed coding theorems with additive
input constraints~\cite{HolevoConstrained1997}, identifying constrained
maximization of the Holevo information as the capacity benchmark for
communication with limited transmission resources.

Capacity alone, however, does not describe the rate--error trade-off at
finite blocklength. The classical second-order theory, originating with
Strassen~\cite{Strassen1962} and 
expanded by Polyanskiy, Poor, and Verd{\'u}~\cite{PPV2010} and Hayashi~\cite{Hayashi2009}, identifies
information variance as the parameter governing the Gaussian correction
to capacity. In the quantum setting, Wang and Renner~\cite{wang_renner}
related one-shot c--q coding to quantum hypothesis testing, while
Li~\cite{Li2014} and Tomamichel and Hayashi~\cite{TomamichelHayashi2013}
established second-order hypothesis-testing results governed by quantum
relative-entropy variance. Building on this framework, Tomamichel and
Tan~\cite{TomamichelTan2015} obtained matching second-order asymptotics
for finite-dimensional c--q channels and, more generally, image-additive
quantum channels. The one-shot and second-order coding results for c--q channels were later sharpened by Cheng \cite{PRXQuantum.4.040330}. These second-order results for classical–quantum channels characterize the $\sqrt{n}$-order
correction to the logarithm of the optimal code size at fixed
nonvanishing error probability, but do so without imposing input cost constraints.

With resource constraints, the statistical form of the constraint
introduces a further issue. An almost-sure (a.s.) cost constraint
bounds the cost of every transmitted codeword, whereas an
expectation-only constraint bounds the cost averaged over the messages and any encoder randomness. For classical channels, Kostina and Verd{\'u}~\cite{KostinaVerdu2015}
developed strong-converse and dispersion results under an almost-sure cost constraint using a cost-tilted information density.
Related distinctions arise in optical quantum communication. Wilde and
Winter~\cite{WildeWinter2014} showed that a mean-photon-number constraint
alone does not yield a strong converse for the pure-loss bosonic
channel, whereas an appropriate photon-number occupation constraint
does. Wilde, Renes, and Guha~\cite{WildeRenesGuha2016} subsequently
obtained second-order achievability bounds for that channel. These
results concern infinite-dimensional output systems and photon-number
constraints rather than moments of a classical codeword cost, but they
illustrate why the form of a resource constraint matters even for
first-order fixed-error asymptotics.

An expectation-only constraint permits substantial variation in codeword cost across messages, including costs well above the nominal cost budget. In the fixed nonvanishing average-error regime for classical channels,
this freedom can affect even the first-order asymptotics: under an
expectation-only constraint, the strong converse fails \cite[Theorem 77]{Polyanskiy2010}. This motivates
imposing a variance constraint
that bounds the
standard deviation of the block-average cost by a constant $\sqrt{V}$ times
$1/\sqrt{n}$~\cite{DMC_mean_var}. 
For every positive finite
variance budget $V$, this restores the constrained capacity as a first-order, strong-converse
threshold, while allowing $\sqrt{n}$-scale fluctuations in total cost. Under the regularity conditions of their second-order theorems, this
controlled variability improves performance relative to the almost-sure constraint
benchmark \cite{improved_coding_performance_cost_variability}. Under the mean and variance cost constraints, results for discrete memoryless channels (DMC) are presented in \cite{DMC_mean_var} and those for additive white Gaussian noise (AWGN) channels are given in \cite{Gaussian_mean_var}. The
optimal second-order term is characterized by the scalar moment
problem in \eqref{eq:K-def}, minimizing an averaged Gaussian CDF subject to mean and variance
constraints. It is known that 
a minimizer can be
taken to have at most three mass points
\cite[Lemma~3 and Corollary~2]{Gaussian_mean_var}. It has also been noted that the variance budget $V$ interpolates the second-order behavior between that of the a.s.\ and the expectation-only constraints as $V \to 0$ and $V \to \infty$, respectively. 

\subsection{Summary of contributions}

We establish a classical--quantum generalization of the mean--variance
cost theorem of \cite{DMC_mean_var}. We consider a memoryless channel
$x\in\cX\mapsto\rho_B^x$, where $\cX$ is a finite alphabet and $\rho^x_B$ is a state of $B$, a
finite-dimensional quantum system. The sender chooses a classical
codeword, without feedback, and the receiver may perform an arbitrary
collective positive operator-valued measure (POVM) on $B^n$. For a
bounded cost function $c\colon \cX\to[0,\infty)$ and a cost constraint $\Gamma \geq 0$, the code is constrained to satisfy
\begin{align}
  \E\!\left[\sum_{i=1}^n c(X_i)\right]
  &\le n\Gamma,
  \label{eq2:intro-mean-cost}\\
  \Var\!\left(\sum_{i=1}^n c(X_i)\right)
  &\le nV,
  \label{eq2:intro-var-cost}
\end{align}
where $V>0$ is fixed and finite. The randomness in
\eqref{eq2:intro-mean-cost} and \eqref{eq2:intro-var-cost} is induced
jointly by the uniformly distributed message and, when the encoder is
stochastic, its private randomness.

We prove matching second-order converse and achievability bounds at strictly
cost-limited points where the constrained Holevo capacity $C(\Gamma)$
has a unique optimizing input distribution $P^\star$, is differentiable
with $C'(\Gamma)>0$, and has positive conditional dispersion. Writing
$\rho_B^\star\coloneqq\sum_x P^\star(x)\rho_B^x$, this dispersion is given by
$V_{\mathrm{cq}}(\Gamma)\coloneqq\sum_x P^\star(x)V(\rho_B^x\|\rho_B^\star)$,
where $V(\rho\|\sigma)$ denotes the quantum relative-entropy variance.
The first-order threshold remains $C(\Gamma)$ for every fixed error
probability in $(0,1)$. The optimal second-order term is given by the
same scalar Gaussian moment problem as in the classical theorem of \cite{DMC_mean_var},
with the classical conditional information variance replaced by
$V_{\mathrm{cq}}(\Gamma)$. In particular, noncommutativity does not
introduce an additional optimization over cost fluctuations. Furthermore, we prove an $O(\log n)$ remainder term in the asymptotic expansion of the logarithm of the optimal code size, which sharpens the $o(\sqrt{n})$ term in the classical mean--variance theorems of \cite{DMC_mean_var, Gaussian_mean_var}. 

As mentioned above, a minimizer for the scalar moment
problem in \eqref{eq:K-def} can be
taken to have at most three mass points
\cite[Lemma~3 and Corollary~2]{Gaussian_mean_var}. Here,
we  resolve the support question:
Proposition~\ref{prop:K-properties} proves that its minimizing law is
unique and, for every positive finite variance allowance, has exactly
two support points. This sharpens the earlier three-point bound for the scalar Gaussian moment problem appearing
in both the classical and c--q coding theorems.

Establishing our main results for classical--quantum channels requires more than replacing classical
information quantities by their quantum counterparts. Classical converse proofs broadly based on the meta-converse result \cite[Thm. 27]{PPV2010} (see Proposition \ref{prop:one-shot-meta} for a quantum generalization) use a reference output distribution that is a mixture of type-dependent product distributions; see
\cite[p.~4961]{Hayashi2009} and
\cite[Sec.~V]{DMC_mean_var}. After fixing a codeword, a pointwise
comparison selects from this reference mixture the product component indexed by the codeword type, yielding an additive single-letter information density \cite[Sec. V]{DMC_mean_var}. However, 
the
analogous quantum reference is a mixture of generally noncommuting
product states; its eigenbasis
depends on the entire mixture rather than on the type component associated
with the transmitted codeword. Consequently, applying the Nussbaum--Szko\l{}a construction directly to the pair of codeword output and reference mixture states need not yield a log-likelihood ratio that decomposes into a sum of independent single-letter terms, obstructing the Berry--Esseen argument used in the classical converse.

Tomamichel and Tan
\cite{TomamichelTan2015} avoid this
difficulty by selecting a product component through operator
domination (see, e.g., Lemma \ref{lem:component-domination}) before applying their product-state estimates. Our
converse uses the same component-selection principle. The additional requirement here is to retain the probabilities of
the different codeword costs. The mean--variance constraints permit fluctuations of order
$\sqrt n$ in total cost, whose distribution affects the
second-order error probability. The maximum over individual
codewords in the one-shot converse of
\cite[Proposition~5]{TomamichelTan2015} does not retain these
probabilities. Proposition~\ref{prop:one-shot-meta} instead keeps
the input law in a joint c--q hypothesis-testing problem.

To analyze this joint testing problem, we make its conditional
tests explicit. Starting from an arbitrary stochastic code,
Proposition~\ref{prop:bayes-tests} constructs a binary test for
each realized codeword $x^n$ by averaging the decoder's POVM elements
against the posterior distribution of the message given that
codeword. The test associated with \(x^n\) is understood as accepting the codeword hypothesis corresponding to \(\rho_{B^n}^{x^n} =\bigotimes_{i=1}^n\rho_B^{x_i}\). These tests preserve the conditional decoding errors and
their original averaging law, and have average acceptance
probability $1/M$ against any fixed reference state, where $M$ is
the number of messages. Markov's inequality then upper bounds the acceptance probability of the codeword test under the reference state outside a set of vanishing input probability. We take the reference state to be a universal type-output state (cf.~the type-output component in \cite[(105)]{TomamichelTan2015}) described as follows. Let $\mathcal{P}_n(\mathcal{X})$ denote the set of all types. For every $n$-type $t \in \mathcal{P}_n(\mathcal{X})$, define $\rho_B^t\coloneqq\sum_x t(x)\rho_B^x$.
Consider the universal type-output state and its componentwise
operator bound:
\begin{align}
  \sigma_{B^n}^{\mathrm{univ}}
  &\coloneqq
  \frac1{|\cP_n(\cX)|}
  \sum_{s\in\cP_n(\cX)}(\rho_B^s)^{\otimes n},
  \label{eq:universal-state-intro}\\
  \sigma_{B^n}^{\mathrm{univ}}
  &\ge
  \frac1{|\cP_n(\cX)|}(\rho_B^t)^{\otimes n},
  \qquad t\in\cP_n(\cX).
  \label{eq:operator-component-intro}
\end{align}
For a codeword $x^n$ of type $t$, the positive-semidefinite inequality
\eqref{eq:operator-component-intro} 
transfers a bound on the acceptance probability of the codeword test under \(\sigma_{B^n}^{\mathrm{univ}}\) to an acceptance bound under \((\rho_B^t)^{\otimes n}\) (see \eqref{eq:component-trace-domination}).
Because the number of types is polynomial in $n$, the resulting loss in
the testing threshold is only logarithmic. Hence, we select the relevant type component after which the hypothesis-testing problem is between two product states
\begin{equation}
  \rho_{B^n}^{x^n}=\bigotimes_{i=1}^n\rho_{B}^{x_i}
  \quad\text{and}\quad
  (\rho_B^t)^{\otimes n}.
\end{equation}
The subsequent Nussbaum--Szko\l{}a reduction is therefore applied to the product pair
$\rho_{B^n}^{x^n}$ and
$(\rho_B^t)^{\otimes n}$. For types near
$P^\star$, the uniform product-state normal approximation in
Proposition~\ref{prop:uniform-qht} supplies the required Gaussian
estimate. The converse combines these local central-limit-theorem (CLT)
estimates with coarser concentration bounds for the remaining
types, averages the conditional-error bounds under the original
input law, and then optimizes over the allowed cost moments.

For achievability, the unique two-point optimizer of \eqref{eq:K-def}
identified in Proposition~\ref{prop:K-properties} specifies exactly two
nearby target cost levels and their
associated probabilities. We partition the message set into classes
with these asymptotic proportions and assign each class a
constant-composition c--q "payload" code. We prescribe
the number of messages for each class and transmit the message's
class label in an initial block of length $O(\log n)$. This
class-label prefix serves as a header: the receiver first decodes
the label and then applies the corresponding payload measurement.
We can therefore analyze each constant-composition subcode
separately, rather than use a single coding argument whose average output state is a mixture of generally noncommuting type-class average output states.
The logarithmic header length and quantitative control of the remaining
approximation errors lead to the $O(\log n)$ remainder in the optimal
code-size expansion.

The code construction thus separates information fluctuations within a fixed composition from
fluctuations of the codeword cost across message classes. The former are governed by quantum conditional
information variance; the latter remain subject to the
classical scalar moment optimization. This separation explains why the
mean--variance formula retains its classical form despite the
noncommutativity of the channel outputs. When those outputs commute,
our result reduces to the corresponding classical mean--variance
coding theorem.

\subsection{Paper organization}

The balance of the paper is organized as follows.
Section~\ref{sec:prelims} introduces the coding problem, basic definitions,
regularity assumptions, and preliminary results.
Section~\ref{sec:main} states the main theorem and discusses its
interpretation, the zero-variance benchmark, and the reduction to classical
channels when the output states commute.
Section~\ref{sec:qht} states the technical results used by both the achievability and converse proofs: quantum hypothesis testing,
the uniform product-state normal approximation and coarse concentration
bound, and the supporting-line identity for the constrained capacity.
Section~\ref{sec:converse-tools} develops the converse tools, including
quantitative stability of the constrained optimizer, decoder-induced
codeword tests, and typewise testing bounds.
Section~\ref{sec:converse_proof} proves the converse part of the main
theorem with an $O(\log n)$ remainder.
Section~\ref{sec:achievability-tools} develops the achievability tools,
including constant-composition coding, distributions at nearby cost
levels, cost-safe type approximation, and auxiliary class-label coding.
Section~\ref{sec:achievability-proof} proves the achievability part of the
main theorem with an $O(\log n)$ remainder. 
The auxiliary proofs are deferred to Appendix~\ref{proofs_appendix} unless
otherwise noted.


\section{Preliminaries}

\label{sec:prelims}

Throughout, we take logarithms to be natural. Let $\mathcal{X}$ be a finite set, and let $\mathcal{H}_B$ be a finite-dimensional Hilbert space with dimension $d_B \geq 2$. Define $\mathcal{S}(B)$ as the set of density operators on $\mathcal{H}_B$. We write the c--q channel as 
\begin{equation}
    \mathcal{N}_{X\to B}\colon x \mapsto \rho_B^x,
\end{equation}
where, for each $x \in \mathcal{X}$, $\rho_B^x$ is a density operator acting on $\mathcal{H}_B$. Identifying the elements of $\mathcal{X}$ with an orthonormal basis $\{|x\rangle\}_{x\in\mathcal{X}}$ of the classical input register $X$, the corresponding completely positive and trace-preserving (CPTP) map representation of the c--q channel is
\begin{align}
    \mathcal{N}_{X\to B}(\sigma_X)
    \coloneqq
    \sum_{x\in\mathcal{X}}
    \langle x| \sigma_X |x\rangle \rho_B^x,
\end{align}
where $\sigma_X \in \mathcal{S}(\mathcal{H}_X)$ is a density operator acting on $\mathcal{H}_X \coloneqq \operatorname{span}\left \{ |x \rangle_X : x \in \mathcal{X} \right \}$. 

We write
\begin{equation}
  \rho_{B}^{x^n}\coloneqq \rho_B^{x_1}\otimes\cdots\otimes\rho_B^{x_n}. \label{rhoBx^n}
\end{equation}
Let $c\colon \cX\to[0,\infty)$ be a bounded cost function and set
\begin{equation}
  c_{\max}\coloneqq\max_xc(x),\qquad
  \Gamma_0\coloneqq\min_xc(x).
\end{equation}
For a sequence $x^n$, we define its normalized cost
\begin{equation}
  \costbar(x^n)\coloneqq \frac1n\sum_{i=1}^nc(x_i).
  \label{eq:sequence-cost}
\end{equation}

\begin{definition}[Length-$n$ code]
\label{nMcodedef}
An $(n,M)$ code consists of a message $M_0$ uniformly distributed on $\{1,\ldots,M\}$, a possibly stochastic encoder $p_{X^n|M_0}$, and a decoding POVM $(Q_m)_{m=1}^M$ on $B^n$.  Its average error probability is
\begin{equation}
  \bar P_{\mathrm e}
  \coloneqq
  1-\frac1M\sum_{m=1}^M\sum_{x^n}
  p_{X^n|M_0}(x^n|m)
  \operatorname{Tr}[Q_m\rho_B^{x^n}]. \label{eq:avg_err_prob}
\end{equation}
The encoder induces the following marginal on $\mathcal{X}^n$:
\begin{equation}
  p_{X^n}(x^n)
  =\frac1M\sum_{m=1}^M p_{X^n|M_0}(x^n|m). \label{49hnh}
\end{equation}
\end{definition}

\begin{definition}[Mean--variance cost constraint]
For $\Gamma>\Gamma_0$ and $V\ge0$, a length-$n$ code obeys the $(\Gamma,V)$ cost constraint if, for $X^n\sim p_{X^n}$,
\begin{align}
  \E[\costbar(X^n)]&\le\Gamma,\label{eq:mean-constraint}\\
  \Var(\costbar(X^n))&\le\frac Vn.\label{eq:variance-constraint}
\end{align}
Let $M^*(n,\epsilon,\Gamma,V)$ denote the largest $M$ for which there exists such a code satisfying $\bar P_{\mathrm e}\le\epsilon$.  We also define
\begin{equation}
  \bar{P}_{\mathrm e}^*(n,M,\Gamma,V)
  \coloneqq
  \inf\left\{\bar P_{\mathrm e}:\text{there exists an $(n,M)$ code obeying \eqref{eq:mean-constraint}--\eqref{eq:variance-constraint}}\right\}.
  \label{eq:Pe-star-def}
\end{equation}
\end{definition}

Let $\mathcal{P}(\mathcal{X})$ be the set of probability distributions on $\mathcal{X}$. Let $\mathcal{P}_n(\mathcal{X})$ be the set of $n$-types on $\mathcal{X}$ so that $\mathcal{P}_n(\mathcal{X}) \subset \mathcal{P}(\mathcal{X})$. For a type $t\in\cP_n(\cX)$, let $\mathcal{T}_t$ denote its type class.  We note the standard bound $|\cP_n(\cX)|\le(n+1)^{|\cX|}$ \cite[Lemma 2.2]{korner1}. For a probability distribution $P \in \mathcal{P}(\mathcal{X})$, define
\begin{align}
\rho_B^P&\coloneqq\sum_xP(x)\rho_B^x,\label{eq:rhoP}\\
  \rho_{XB}^P&\coloneqq\sum_xP(x)|x\rangle\!\langle x|_X\otimes\rho_B^x.
\end{align}
For a state $\rho$, we write $\supp(\rho) = \operatorname{ker}(\rho)^\perp$. In other words, $\supp(\rho)$ is the span of the eigenvectors of $\rho$ with strictly positive eigenvalues. If $P(x) > 0$, we have $\supp(\rho_B^x) \subseteq \supp(\rho_B^P)$. This follows from the fact that 
\begin{align}
    \supp(\rho_B^P) = \operatorname{span}\! \left(\bigcup_{x:P(x) > 0} \supp(\rho_B^x) \right).
\end{align}

For states $\rho$ and $\sigma$ such that $\supp(\rho)\subseteq\supp(\sigma)$, define the entropy, relative entropy, and relative-entropy variance respectively as
\begin{align}
   H(\rho) &\coloneqq -\operatorname{Tr} [\rho \log \rho],\\ 
  D(\rho\|\sigma)
  &\coloneqq\operatorname{Tr}[\rho\left(\log\rho-\log\sigma\right)],\label{eq:rel-ent}\\
  V(\rho\|\sigma)
  &\coloneqq
  \operatorname{Tr}\!\left[
  \rho\left(\log\rho-\log\sigma-D(\rho\|\sigma) I\right)^2
  \right].\label{eq:rel-var}
\end{align}
We further define $D(\rho \| \sigma) = +\infty$ when $\supp(\rho)\nsubseteq\supp(\sigma)$.

The Holevo information induced by $P$ is defined as
\begin{align}
  I(P,\mathcal{N})
  &\coloneqq I(X;B)_{\rho^P}\notag\\
  &=D(\rho_{XB}^P\|\rho_X^P\otimes\rho_B^P)\notag\\
  &=\sum_{x:P(x) >0}P(x)D(\rho_B^x\|\rho_B^P)\notag\\
  &= H(\rho_B^P)-\sum_xP(x)H(\rho_B^x).
  \label{eq:holevo-info}
\end{align}
We define the conditional information variance induced by $P$ as in \cite{TomamichelTan2015}: 
\begin{equation}
  V(P,\mathcal{N})
  \coloneqq
  \sum_{x:P(x) > 0}P(x)V(\rho_B^x\|\rho_B^P).
  \label{eq:VP}
\end{equation}
For $\Gamma \geq \Gamma_0$, we define the 
constrained Holevo capacity as 
\begin{equation}
  C(\Gamma)
  \coloneqq
  \max_{P:\,\E_P[c(X)]\le\Gamma}I(P,\mathcal{N}).
  \label{eq:capacity-cost}
\end{equation}
For $\Gamma > \Gamma_0$, the function $C(\Gamma)$ is finite, nondecreasing, concave, and continuous in $\Gamma$. Let $C_{\max}$ denote the unconstrained capacity: 
\begin{equation}
  C_{\max}\coloneqq\max_P I(P,\mathcal{N}).
\end{equation}
Let $\Gamma^*$ be the smallest $\Gamma$ for which $C(\Gamma)=C_{\max}$. We impose the following regularity hypotheses.

\begin{assumption}[Regular point]
\label{ass:regular}
At the chosen $\Gamma$:
\begin{enumerate}[label=(A\arabic*)]
\item \label{ass1b} $\Gamma\in(\Gamma_0,\Gamma^*)$, where we assume that $\Gamma^* > \Gamma_0$;
  \item \label{ass2b} the maximizer $P^\star$ in \eqref{eq:capacity-cost} is unique;
  \item \label{ass3b} $C(\Gamma)$ is differentiable at $\Gamma$;
  \item \label{ass4b} the conditional c--q dispersion defined in \eqref{eq:V-cq-def} below is strictly positive.
\end{enumerate}
\end{assumption}

Proposition \ref{prop:golden} shows that \(C(\cdot)\) is strictly increasing on \((\Gamma_0,\Gamma^*)\) and that \(\lambda=C'(\Gamma)>0\) at the chosen point. In particular, every optimizer at a $\Gamma \in (\Gamma_0,\Gamma^*)$ saturates the cost constraint. Define
\begin{align}
  \lambda &\coloneqq C'(\Gamma),\\
  \rho_B^\star & \coloneqq\rho_B^{P^\star}
  =\sum_xP^\star(x)\rho_B^x.
\end{align}

\begin{proposition}[Cost-constrained Holevo optimality conditions]
\label{prop:golden}
Under Assumptions \ref{ass1b} and \ref{ass3b}, the function $C(\cdot)$ is strictly increasing on
$(\Gamma_0,\Gamma^\ast)$ and $\lambda > 0$. Moreover, for any maximizer $P^\star$, we have $\E_{P^\star}[c(X)]=\Gamma$, and for every $x\in\cX$,
\begin{equation}
  D(\rho_B^x\|\rho_B^\star)
  \le
  C(\Gamma)+\lambda(c(x)-\Gamma).
  \label{eq:golden-ineq}
\end{equation}
Moreover, equality holds whenever $P^\star(x)>0$:
\begin{equation}
  D(\rho_B^x\|\rho_B^\star)
  =
  C(\Gamma)+\lambda(c(x)-\Gamma).
  \label{eq:golden-eq}
\end{equation}
Consequently, $\supp(\rho_B^x)\subseteq\supp(\rho_B^\star)$ for every $x$.
\end{proposition}

At the constrained optimizer $P^\star$, we define 
\begin{equation}
  \cqV(\Gamma)
  \coloneqq
  V(P^\star,\mathcal{N})
  =\sum_{x: P^\star(x) > 0}P^\star(x)V(\rho_B^x\|\rho_B^\star).
  \label{eq:V-cq-def}
\end{equation}
This is the direct quantum analogue of the dispersion appearing in various classical channel coding theorems, including in the mean--variance-cost theorem. The conditional variance $\cqV(\Gamma)$ differs in general from the
relative-entropy variance of the joint c--q state
$\rho_{XB}^{\star}\coloneqq\rho_{XB}^{P^\star}$. The latter is equal to 
\begin{align}
  V(\rho_{XB}^{\star}\|\rho_X^\star\otimes\rho_B^\star)
  &= \sum_{x: P^\star(x) > 0} P^\star(x)V(\rho_B^x\|\rho_B^\star)
+\Var_{P^\star}\!\left(D(\rho_B^X\|\rho_B^\star)\right) \\
  &= \cqV(\Gamma)+\lambda^2\Var_{P^\star}\!\left(c(X)\right),
  \label{eq:total-variance-decomp}
\end{align}
where the last equality above follows from \eqref{eq:golden-eq}. 

Next, the following lemma implies the stability of the constrained optimizer $P^\star$ in the following sense. Assuming that $P^\star$ is unique, then
for every sequence of distributions $(P_n)_{n\in\mathbb{N}}$,
\begin{align}
    \mathbb{E}_{P_n}\left [c(X) \right] \leq \Gamma + o(1) \quad \text{ and } \quad I(P_n, \mathcal{N}) \longrightarrow C(\Gamma) \,\, \implies \,\, P_n \longrightarrow P^\star. \label{4ibj}  
\end{align}

\begin{lemma}[Uniform capacity gap away from $P^\star$]
\label{lem:stability}
Suppose Assumption \ref{ass2b} holds. 
Fix any $\beta > 0$. There exist $\eta>0$ and $\delta>0$ such that for every distribution $P$ satisfying
\begin{equation}
  \E_P [c(X)]\le\Gamma+\eta,
  \qquad
  \norm{P-P^\star}_1\ge \beta,
\end{equation}
we have 
\begin{equation}
  I(P,\mathcal{N})\le C(\Gamma)-\delta.
  \label{eq:stability-gap}
\end{equation}
\end{lemma}

\begin{lemma}[Local Lipschitz continuity of the conditional variance]
\label{lem:V-continuity} Under Assumption \ref{ass:regular}, there exists a neighborhood $\mathcal U$ of $P^\star$ in
$\mathcal P(\cX)$ on which both $P\mapsto V(P,\mathcal{N})$ and
$P\mapsto\sqrt{V(P,\mathcal{N})}$ are Lipschitz continuous with
respect to $\left\|\cdot\right\|_1$. In particular, $P_n\to P^\star$ implies that $ V(P_n,\mathcal{N})\to\cqV(\Gamma)$. 
\end{lemma}

\subsection{The scalar Gaussian moment problem}
\label{sec:K}

Let $\PhiG$ and $\phiG$ denote the standard normal distribution and density functions:
\begin{align}
  \PhiG(z)&\coloneqq\int_{-\infty}^z \phiG(u)\,\dd u,\\
  \phiG(z)&\coloneqq\frac1{\sqrt{2\pi}}e^{-z^2/2}.
\end{align}

\begin{definition}[Mean--variance Gaussian moment function]
For $a\in\R$ and $v\ge0$, define
\begin{equation}
  \mathcal K(a,v)
  \coloneqq
  \inf_Z
  \left\{
  \E[\PhiG(Z)]:
  \E[Z]\ge a,\ 
  \Var(Z)\le v
  \right\},
  \label{eq:K-def}
\end{equation}
where the infimum is over all real-valued random variables $Z$.
\end{definition}

Prior work showed that, for $v>0$, a minimizer of \eqref{eq:K-def} exists with two or three support points. Numerical examples suggested that two points suffice
in some regimes~\cite[Corollary~2 and Sec.~II-A]{Gaussian_mean_var}.
The following result settles the support question for all parameters
and establishes uniqueness. It also strengthens the strict monotonicity of \(a\mapsto\mathcal K(a,v)\) by providing a quantitative lower bound on its increase (cf. \cite[Lemma 3]{Gaussian_mean_var}). 

\begin{proposition}[Two-point optimizer and basic properties of $\mathcal K$]
\label{prop:K-properties}
For every $a\in\R$ and finite $v\ge0$:
\begin{enumerate}[label=(\roman*)]
  \item \label{krv1} an optimizing probability distribution exists and
  is unique;
  \item \label{krv2} if $v>0$, this distribution has
  exactly two support points; if $v=0$, it is the point mass at $a$;
  \item \label{krv3} $(a,v)\mapsto\mathcal K(a,v)$ is Lipschitz
  continuous. More precisely, for all $a,b\in\mathbb R$ and finite
  $v,w\ge0$,
  \begin{equation}
    |\mathcal K(a,v)-\mathcal K(b,w)|
    \le\frac{|a-b|}{\sqrt{2\pi}}
       +\frac{|v-w|}{2\sqrt{2\pi e}};
    \label{eq:K-joint-Lipschitz}
  \end{equation}
  \item \label{krv4} for fixed finite $v$, the function
  $a\mapsto\mathcal K(a,v)$ is strictly increasing. In fact,
  for every compact interval $J\subset\mathbb R$, there is a constant
  $m_{J,v}>0$ such that
  \begin{equation}
      \mathcal K(b,v)\ge\mathcal K(a,v)+m_{J,v}(b-a),
    \qquad a<b,\quad a,b\in J; \label{-9lkk}
  \end{equation}
  \item  \label{krv5} for fixed finite $a$,
  the function $v\mapsto\mathcal K(a,v)$ is strictly decreasing;
  \item \label{krv6} for fixed finite $v$, the function $\mathcal K(a,v)$ has limits
  $0$ and $1$ as $a\to-\infty$ and $a\to+\infty$, respectively.
\end{enumerate}
Moreover, for $v>0$,
\begin{equation}
  \mathcal K(a,v)
  =\min_{d>0}
  \frac{v\,\PhiG(a-d)+d^2\PhiG(a+v/d)}{v+d^2}.
  \label{eq:K-two-point}
\end{equation}
The minimizing $d=d(a,v)>0$ is unique, and the optimizing law is
\begin{equation}
  Z_{a,v}=
  \begin{cases}
    a-d, & \text{with probability }\displaystyle\frac{v}{v+d^2},\\[6pt]
    a+v/d, & \text{with probability }\displaystyle\frac{d^2}{v+d^2}.
  \end{cases}
  \label{eq:K-optimizer}
\end{equation}
\end{proposition}

\section{Main theorem}
\label{sec:main}

We now state the principal result of our paper. 

\begin{theorem}[Second-order c--q coding with mean and variance cost constraints]
\label{thm:main}
Fix $\Gamma > 0$, $V > 0$ and $\epsilon \in (0, 1)$. Suppose Assumption~\ref{ass:regular} holds.  Define
\begin{equation}
  r^*(\epsilon,\Gamma,V)
  \coloneqq
  \max\!\left\{
  r\in\R:
  \mathcal K\!\left(
  \frac{r}{\sqrt{\cqV(\Gamma)}},
  \frac{\lambda^2V}{\cqV(\Gamma)}
  \right)
  \le\epsilon
  \right\},
  \label{eq:r-star}
\end{equation}
where $\lambda=C'(\Gamma)$. Then
\begin{equation}
  \log M^*(n,\epsilon,\Gamma,V)
  =nC(\Gamma)+\sqrt n\, r^*(\epsilon,\Gamma,V)+O(\log n).
  \label{eq:rate-expansion-main}
\end{equation}
The result can also be expressed in terms of the optimal error probability.
For every fixed $r\in\R$ and every sequence of positive integers
$M_n(r)$ satisfying
\begin{equation}
  \log M_n(r)=nC(\Gamma)+r\sqrt n+O(\log n),
\end{equation}
we have
\begin{equation}
  \bar{P}_{\mathrm e}^*(n,M_n(r),\Gamma,V)
  =
  \mathcal K\!\left(
  \frac{r}{\sqrt{\cqV(\Gamma)}},
  \frac{\lambda^2V}{\cqV(\Gamma)}
  \right) + O\!\left(\frac{\log n}{\sqrt{n}}\right).
  \label{eq:error-form-main}
\end{equation}

\end{theorem}

\begin{remark}[How cost variability affects the second-order term]
\label{rem:cost-variability-interpretation}
Consider a code with logarithmic size
$nC(\Gamma)+\sqrt n\,r+o(\sqrt n)$, where $r$ is the second-order coding rate. A nearby cost level
$\Gamma+u/\sqrt n$, with fixed $u\in\mathbb R$, changes the capacity per
channel use by $\lambda u/\sqrt n+o(n^{-1/2})$. Thus, for a message class
containing a fixed positive fraction of the codebook and using a
near-optimal composition at that cost, the effective second-order rate
relative to its cost-adjusted capacity is $r-\lambda u$. The Gaussian approximation for such a class gives the error benchmark $\Phi((r-\lambda u)/\sqrt{V_{\mathrm{cq}}(\Gamma)})$.
A positive cost deviation lowers this benchmark, whereas a negative
deviation raises it.

Across the codebook, the scaled cost deviation
$U_n \coloneqq \sqrt n(\bar{c}(X^n)-\Gamma)$ has mean at most zero and variance at most $V$.
The corresponding Gaussian argument \(Z_n\coloneqq (r-\lambda U_n)/\sqrt{V_{\mathrm{cq}}(\Gamma)}\) has mean at least
$r/\sqrt{V_{\mathrm{cq}}(\Gamma)}$ and variance at most
$\lambda^2V/V_{\mathrm{cq}}(\Gamma)$, which are precisely the two parameters
of $\mathcal K$ in the theorem. The converse shows that optimizing the
averaged error benchmark gives a lower bound on the asymptotic error
of every admissible code, and achievability realizes this bound using
exactly two cost levels.
\end{remark}

\subsection{The zero-variance limit and the constant-composition benchmark}
\label{sec:zero-variance}

When $V=0$, the cost random variable must be deterministic under the
uniformly selected message and any encoder randomness. Together with the
mean-cost constraint, this means that $\costbar(X^n)=g_n$ almost surely
for some deterministic $g_n\le\Gamma$. Thus every realized codeword has
the same total cost. This is stronger than the almost-sure constraint
$\costbar(X^n)\le\Gamma$, which permits different codewords to have
different costs below the common upper bound.

In the classical setting, these different constraints can nevertheless
have the same first- and second-order benchmarks. For classical DMCs,
under certain regularity conditions, suitably chosen
constant-composition codes attain the dispersion under an almost-sure
cost constraint~\cite[Sec.~III]{KostinaVerdu2015}; such codes also satisfy
the zero-variance constraint. For the AWGN channel, Polyanskiy, Poor,
and Verd{\'u}~\cite[Theorem~54]{PPV2010} established that equal-power and
maximal-power constraints have the same first- and second-order
asymptotics. These results motivate considering the analogous
constant-composition benchmark for c--q channels.

For the present c--q channel with Assumption \ref{ass:regular} in place,  Proposition \ref{prop:cc-achievability} states that the analogous benchmark is achieved
by constant-composition codes with feasible types approaching $P^\star$
and common normalized costs $g_n\le\Gamma$ satisfying
$\Gamma-g_n=O(1/n)$. These types satisfy
$nI(t_n,\mathcal N)=nC(\Gamma)+O(\log n)$ by Lemma \ref{lem:type-approx} and
$V(t_n,\mathcal N)\to V_{\mathrm{cq}}(\Gamma)$ by Lemma \ref{lem:V-continuity}. Hence, for $M_n(r)$
defined in Theorem~\ref{thm:main}, the normalized excess rate converges as
\begin{equation}
    \frac{\log M_n(r)-nI(t_n,\mathcal N)}{\sqrt{nV(t_n,\mathcal N)}} \longrightarrow \frac{r}{\sqrt{V_{\mathrm{cq}}(\Gamma)}}.  \end{equation}
Proposition~\ref{prop:cc-achievability} therefore supplies
codes of size $M_n(r)$, all of whose codewords have type $t_n$, with
average error probabilities satisfying
\begin{align}
  \limsup_{n\to\infty}\bar P_e^{(n)}
  &\le
  \Phi\!\left(\frac{r}{\sqrt{V_{\mathrm{cq}}(\Gamma)}}\right).
  \label{eq:cc-zero-variance-error}
\end{align}
Every such code satisfies both the zero-variance and the almost-sure
cost constraints, so \eqref{eq:cc-zero-variance-error} is an
achievability bound for both problems.

The positive-variance formula in Theorem~\ref{thm:main} is consistent
with this achievable benchmark. Since $\mathcal K(a,0)=\Phi(a)$ and
$\mathcal K$ is continuous at zero variance, the limiting optimal error
specified by that theorem satisfies
\begin{align}
  \lim_{V\downarrow0}
  \mathcal K\!\left(
    \frac{r}{\sqrt{V_{\mathrm{cq}}(\Gamma)}},
    \frac{\lambda^2V}{V_{\mathrm{cq}}(\Gamma)}
  \right)
  &=
  \Phi\!\left(\frac{r}{\sqrt{V_{\mathrm{cq}}(\Gamma)}}\right).
  \label{eq:zero-variance-error-limit}
\end{align}
Thus the small-variance limit recovers precisely the Gaussian error
bound \eqref{eq:cc-zero-variance-error} achievable by the constant-composition construction.

For the zero-variance constraint, a matching converse follows directly
from the statement of Theorem~\ref{thm:main}: every zero-variance code
is feasible for every fixed positive variance budget $V$, and therefore
$\bar P_e^*(n,M_n(r),\Gamma,0)\ge
\bar P_e^*(n,M_n(r),\Gamma,V)$. Taking the limit inferior in \(n\), applying the theorem for each fixed \(V>0\), and then letting \(V\downarrow0\) yields a lower bound on the asymptotic optimal error probability given by the right-hand side of \eqref{eq:zero-variance-error-limit}. Together with
\eqref{eq:cc-zero-variance-error}, this yields the following corollary.

\begin{corollary}[Zero-variance cost]
\label{cor:V0}
Suppose Assumption \ref{ass:regular} holds. Then for every $r\in\mathbb R$,
\begin{align}
  \lim_{n\to\infty}\bar P_e^*(n,M_n(r),\Gamma,0)
  &=
  \Phi\!\left(\frac{r}{\sqrt{V_{\mathrm{cq}}(\Gamma)}}\right).
  \label{eq:zero-variance-optimal-error}
\end{align}
Equivalently, for every $\epsilon\in(0,1)$,
\begin{align}
  \lim_{n\to\infty}
  \frac{\log M^*(n,\epsilon,\Gamma,0)-nC(\Gamma)}{\sqrt n}
  &=
  \sqrt{V_{\mathrm{cq}}(\Gamma)}\,\Phi^{-1}(\epsilon).
  \label{eq:zero-variance-second-order}
\end{align}
\end{corollary}

For the almost-sure constraint, specializing the converse argument of
Section~\ref{sec:converse_proof} also gives the matching Gaussian lower
bound; we do not develop this separate specialization further
here.

\subsection{Commuting channels and reduction to the classical theorem}

Let us now consider the case when all output states $(\rho_B^x )_x$ commute. Intuitively, this case should reduce to the classical setting from \cite{DMC_mean_var}, and we argue this point briefly here. Choose a common eigenbasis and write
\begin{equation}
  \rho_B^x=\sum_yW(y|x)|y\rangle\!\langle y|.
\end{equation}
Then
\begin{align}
  D(\rho_B^x\|\rho_B^P)
  &=D(W(\cdot|x)\|Q_P),\\
  V(\rho_B^x\|\rho_B^P)
  &=\Var_{Y\sim W(\cdot|x)}
  \left[
  \log\frac{W(Y|x)}{Q_P(Y)}
  \right],
\end{align}
where $Q_P(y)=\sum_xP(x)W(y|x)$.  Therefore
\begin{equation}
  \cqV(\Gamma)
  =\sum_xP^\star(x)
  \Var_{W(\cdot|x)}
  \!\left[
  \log\frac{W(Y|x)}{Q^\star(Y)}
  \right],
\end{equation}
which is exactly the conditional dispersion in the classical mean--variance-cost theorem.  Theorem~\ref{thm:main} consequently reduces to the classical case.

\section{Tools for converse and achievability \label{sec:qht}}

In this section, we present the quantum hypothesis-testing estimates and
the supporting-line identity used in both the converse and achievability arguments.

\subsection{Quantum hypothesis testing}

Both the achievability and converse analyses in channel coding can be framed in terms of quantum hypothesis testing. Let the null hypothesis be that the state is $\rho$, and the alternative hypothesis be that it is $\sigma$. For a state $\rho$, a positive semidefinite operator $\sigma$, and $\epsilon\in[0,1)$, define
\begin{align}
  \beta_\epsilon(\rho\|\sigma)
  &\coloneqq
  \inf\left\{
  \operatorname{Tr}[Q\sigma]:
  0\le Q\le\one,
  \operatorname{Tr}[Q\rho]\ge1-\epsilon
  \right\},\\
  D_h^\epsilon(\rho\|\sigma)
  &\coloneqq-\log \beta_\epsilon(\rho\|\sigma).
  \label{eq:Dh-def}
\end{align}
Here, $D_h^\epsilon(\rho\|\sigma)$ is called the $\epsilon$-hypothesis testing divergence, and $\beta_\epsilon(\rho\|\sigma)$ is the smallest probability of accepting $\rho$ when the true state is $\sigma$ among all tests that accept $\rho$ with probability at least $1-\epsilon$ when the true state is $\rho$. In statistical terminology, $\operatorname{Tr}[Q\sigma]$ is the type-II error probability and the inequality $\operatorname{Tr}[Q\rho]\ge1-\epsilon$ corresponds to an upper bound of $\epsilon$ on the type-I error probability. Some useful properties of $D_h^\epsilon(\rho \| \sigma)$ can be found in, e.g., \cite{wang_renner,wilde_arXiv_book}.

\subsection{Central limit theorem for hypothesis-testing divergence}

Our subsequent analysis will be reduced to hypothesis testing
between the following pair of tensor-product states:
\begin{equation}
  \rho_B^{x^n}=\bigotimes_{i=1}^n\rho_B^{x_i},
  \qquad
  \sigma_{B^n}= (\rho_B^t)^{\otimes n}, \label{056j4}
\end{equation}
where $x^n$ is a fixed sequence of type $t$. Note that 
\begin{align}
  D(\rho_B^{x^n}\|(\rho_B^t)^{\otimes n})
  &=nI(t,\mathcal{N}),
  \label{eq:type-D}\\
  V(\rho_B^{x^n}\|(\rho_B^t)^{\otimes n})
  &=nV(t,\mathcal{N}),
  \label{eq:type-V}
\end{align}
where $I(t,\mathcal{N})$ and $V(t,\mathcal{N})$ are defined in \eqref{eq:holevo-info} and \eqref{eq:VP}.
Indeed, relative entropy and relative-entropy variance are additive for product pairs, and every symbol $x$ occurs exactly $nt(x)$ times. We shall use the uniform form of the second-order quantum Stein theorem given in Proposition \ref{prop:uniform-qht} below. The product-state normal approximation \eqref{eq:uniform-qht-expansion} is already contained in
\cite[Proposition~16, (72)]
{TomamichelTan2015}; the result below makes explicit its uniformity in the type 
$t$ in a small neighborhood around $P^\star$ and $\epsilon$ in a compact subinterval of $(0, 1)$.

Proposition \ref{prop:uniform-qht} is divided into two parts. The first part \eqref{eq:uniform-qht-expansion} is a uniform second-order CLT/normal approximation for the hypothesis-testing divergence when the type $t$ remains in a sufficiently small neighborhood of $P^\star$. We derive this by associating Nussbaum–Szkoła distributions with the pair of product states in the quantum hypothesis-testing problem, applying the Berry–Esseen theorem uniformly to the resulting scalar log-likelihood ratios, and then using a one-shot comparison between the quantum hypothesis-testing divergence and the classical information-spectrum divergence.

The second part \eqref{eq:uniform-first-order-Dh} is a global coarse concentration bound valid for arbitrary types: instead of a normal approximation, we use only a uniform second-moment bound and Chebyshev's inequality, together with the same one-shot comparison to information-spectrum divergence, to obtain $D_h^{\epsilon_0}\le nI(t,\mathcal N)+O(\sqrt n\log n)$.

\begin{proposition}[Uniform product-state quantum Berry--Esseen]
\label{prop:uniform-qht}
Under Assumption \ref{ass:regular},
there exists a neighborhood
$\mathcal U\coloneqq \{P\in\mathcal P(\cX):\|P-P^\star\|_1<r\}$ for some $r > 0$ such that 
for every compact interval $J\subset(0,1)$, there exist constants
$K_J<\infty$ and $n_J$ such that for all $n\geq n_J$, $n$-types $t\in\mathcal U$, all $x^n\in\mathcal{T}_t$, and all $\epsilon\in J$,
\begin{align}
\Bigl|D_h^\epsilon\bigl(\rho_B^{x^n}\|(\rho_B^t)^{\otimes n}\bigr)
-nI(t,\mathcal N)
-\sqrt{nV(t,\mathcal N)}\,\Phi^{-1}(\epsilon)\Bigr|
&\le K_J\log n.
\label{eq:uniform-qht-expansion}
\end{align}
Moreover, for every fixed $\epsilon_0\in(0,1)$ there is a sequence
$b_n=O(\sqrt n\log(n))$, independent of $t$ and $x^n$,
such that, for every $n$-type $t$ and every $x^n\in \mathcal{T}_t$,
\begin{align}
D_h^{\epsilon_0}\bigl(\rho_B^{x^n}\|(\rho_B^t)^{\otimes n}\bigr)
&\le nI(t,\mathcal N)+b_n.
\label{eq:uniform-first-order-Dh}
\end{align}
\end{proposition}

\textit{Proof outline:} The full proof of Proposition \ref{prop:uniform-qht} is given in Appendix \ref{proofs_appendix}, but we present a proof outline here. By Proposition~\ref{prop:golden}, after restricting the operators to $\supp(\rho_B^\star)$,  the spectra of all states $\{\rho_B^t\}_{t \in \mathcal{U}}$ for a sufficiently small neighborhood $\mathcal{U}$ stay in a common compact subset of $(0,1]$.  For each pair $(\rho_B^x,\rho_B^t)$, choose spectral decompositions
\begin{equation}
  \rho_B^x=\sum_a r_{a|x}|e_{a|x}\rangle\!\langle e_{a|x}|,
  \qquad
  \rho_B^t=\sum_b s_{b|t}|f_{b|t}\rangle\!\langle f_{b|t}|,
\end{equation}
and define the Nussbaum--Szko\l{}a distributions
\begin{align}
  P_{x,t}(a,b)&\coloneqq r_{a|x}|\langle e_{a|x}|f_{b|t}\rangle|^2,\\
  Q_{x,t}(a,b)&\coloneqq s_{b|t}|\langle e_{a|x}|f_{b|t}\rangle|^2.
\end{align}
For $P_{x,t}(a,b) > 0$, define the scalar log-likelihood ratio
\begin{equation}
  L_{x,t}(a,b)\coloneqq\log\frac{P_{x,t}(a,b)}{Q_{x,t}(a,b)}
  =\log r_{a|x}-\log s_{b|t}.
\end{equation}
For \((A,B)\sim P_{x,t}\), the random variable \(L_{x,t}(A,B)\) has mean and variance
\begin{align}
  \E L_{x,t}&=D(\rho_B^x\|\rho_B^t),\\
  \Var(L_{x,t})&=V(\rho_B^x\|\rho_B^t).
\end{align}
For the product states in \eqref{056j4} with $x^n\in\mathcal{T}_t$, let $(A_i,B_i)$, $1\le i\le n$, be
independent random pairs such that $(A_i,B_i)\sim P_{x_i,t}$, and define
\begin{equation}
  S_{n,t}\coloneqq\sum_{i=1}^n L_{x_i,t}(A_i,B_i).
  \label{eq:NS-sum}
\end{equation}
Indeed, the Nussbaum--Szko\l{}a distributions associated with
$(\rho_B^{x^n},(\rho_B^t)^{\otimes n})$ are
$\bigotimes_{i=1}^n P_{x_i,t}$ and
$\bigotimes_{i=1}^n Q_{x_i,t}$, so $S_{n,t}$ is the
log-likelihood ratio under the first product distribution. By independence
and the fact that each symbol $x$ occurs exactly $nt(x)$ times,
\begin{align}
  \E S_{n,t}&=nI(t,\mathcal N),\notag\\
  \Var(S_{n,t})&=nV(t,\mathcal N),
  \label{eq:NS-sum-moments}
\end{align}
in agreement with \eqref{eq:type-D}--\eqref{eq:type-V}.
In particular, the distribution of $S_{n,t}$ depends only
on the type $t$.

Because $\cX$ and $\dim B$ are finite and the eigenvalues $\{s_{b|t} \}_{b, t}$ are uniformly bounded away from zero, the third absolute centered moments of these scalar log-likelihood ratios are uniformly bounded for $t\in\mathcal U$. Furthermore, Assumption~\ref{ass:regular} and Lemma~\ref{lem:V-continuity} imply that, after shrinking $\mathcal U$ if necessary,
\begin{equation}
  V(t,\cN)\ge\frac12\cqV(\Gamma)>0.
\end{equation}
The Berry--Esseen theorem therefore gives a uniform $O(n^{-1/2})$ Gaussian approximation to the standardized sum.

The one-shot comparison \cite[Theorem~14]{TomamichelHayashi2013} between quantum hypothesis-testing divergence and the information-spectrum divergence\footnote{See  \eqref{eq:classical-information-spectrum} for a definition.} of the corresponding Nussbaum--Szko\l{}a pair incurs only $O(\log n)$ at product blocklength $n$.  Combining that comparison with the preceding uniform Berry--Esseen estimate gives \eqref{eq:uniform-qht-expansion}, uniformly for $\epsilon$ in a compact subinterval of $(0,1)$.  

For types not restricted to $\mathcal U$, the same information-spectrum comparison \cite[Theorem~14]{TomamichelHayashi2013} together with a second-moment bound gives the weaker uniform estimate \eqref{eq:uniform-first-order-Dh}. Because $\mathcal{X}$ and $\dim B$ are finite, the smallest eigenvalues of $\rho_B^t$ for an $n$-type can decrease at worst polynomially in $n$ on the support generated by symbols occurring in $t$; the resulting spectral penalty is logarithmic.  A crude Chebyshev bound then gives the $O(\sqrt n\log(n))$ remainder. This completes the proof outline.

\subsection{Supporting-line identity for the constrained Holevo capacity}

Lemma \ref{inter_coro} gives a supporting-line identity, which is a direct consequence of Proposition~\ref{prop:golden}
and Donald's identity~\cite{Donald_1987}, \cite[Eq. (5)]{donald}.
For a distribution $P\in\mathcal P(\mathcal X)$, define
\begin{align}
  g(P)&\coloneqq \E_P[c(X)]-\Gamma,\label{eq:cost-displacement}\\
  F(P)&\coloneqq C(\Gamma)+\lambda g(P)-I(P,\mathcal N),
  \label{eq:supporting-deficit}
\end{align}
and, for each $x\in\mathcal X$, define
\begin{equation}
  k_x\coloneqq C(\Gamma)+\lambda(c(x)-\Gamma)
       -D(\rho_B^x\|\rho_B^\star).
  \label{eq:letterwise-deficit}
\end{equation}
By Proposition~\ref{prop:golden}, $k_x\ge0$ for every $x$, with
equality whenever $P^\star(x)>0$.

\begin{lemma}[Supporting-line identity for the constrained Holevo capacity]
\label{inter_coro}
Under Assumptions~\ref{ass1b} and~\ref{ass3b}, for every distribution
$P$ on $\mathcal X$,
\begin{equation}
  F(P)=D(\rho_B^P\|\rho_B^\star)+\sum_xP(x)k_x.
  \label{eq:exact-supporting-deficit}
\end{equation}
In particular,
\begin{align}
  I(P,\mathcal N)+D(\rho_B^P\|\rho_B^\star)
  &\le C(\Gamma)+\lambda\bigl(\E_P[c(X)]-\Gamma\bigr).
  \label{eq:holevo-upper-bound-strong}
\end{align}
\end{lemma}

\begin{remark}
Our converse uses the supporting-line inequality
\begin{equation}
  I(P,\mathcal N)\le C(\Gamma)+\lambda(\E_P[c(X)]-\Gamma).
  \label{eq:I-supporting-line}
\end{equation}
The exact identity \eqref{eq:exact-supporting-deficit}
is used to control the distance of a type from $P^\star$. Achievability also uses \eqref{eq:exact-supporting-deficit} to construct
distributions at nearby cost levels. On the other hand, the letterwise inequality~\eqref{eq:golden-ineq} 
guarantees the support regularity required for the local
quantum Berry--Esseen argument in
Proposition~\ref{prop:uniform-qht}.
\end{remark}

\section{Converse tools \label{sec:converse-tools}}

In this section, we present several results used in our main converse proof. These results may also be of independent interest, especially in standard converse arguments.

Lemma \ref{lem:stability} establishes that every sequence of input distributions \((P_n)_n\) satisfying \(\mathbb E_{P_n}[c(X)]\le\Gamma+o(1)\) and \(I(P_n,\mathcal N)\to C(\Gamma)\) must converge to \(P^\star\). The following result explicitly upper bounds the distance to $P^\star$
in terms of the supporting-line deficit $F(P)$ and the cost displacement $g(P)$. Recall the functions $g(P)$ and $F(P)$ from \eqref{eq:cost-displacement}--\eqref{eq:supporting-deficit}. The term ``stability'' in Lemma \ref{lem:quantitative-stability} refers to the property that distributions $P$ which nearly satisfy the optimality conditions must be close to the optimizer. Here, \(P^\star\) is the unique constrained optimizer, and $F(P^\star)=g(P^\star)=0.$ The lemma establishes that approximate satisfaction of these two equalities implies closeness to~\(P^\star\).

\begin{lemma}[Quantitative stability of the constrained optimizer]
\label{lem:quantitative-stability}
Under Assumption~\ref{ass:regular}, there is a constant $K<\infty$
such that, for every input distribution $P$,
\begin{equation}
 \left\|P-P^\star\right\|_1
 \le K\bigl(\sqrt{F(P)}+|g(P)|\bigr).
 \label{eq:quantitative-stability}
\end{equation}
\end{lemma}

\subsection{A one-shot meta-converse}

For a finite input alphabet, the converse of
\cite[Proposition~5]{TomamichelTan2015} can be expressed through a maximum
over all possible input sequences at a common hypothesis-testing error
parameter.
However, the maximum discards the probabilities
with which different codeword costs occur. To retain the
information needed for the mean--variance constraints, which apply
to the input distribution itself, we use a
joint c--q formulation of the meta-converse
(cf. \cite[Thm. 27]{PPV2010} in the classical setting). The following hypothesis-testing bound keeps the
encoder-induced input law and the possibly different conditional decoding errors
within the hypothesis-testing problem, subject to their average-error bound.
Given an $(n, M)$ code from Definition \ref{nMcodedef}, let $p_{X^n}$ be its induced input marginal as defined in \eqref{49hnh}. 
Define the induced joint c--q input–output state as 
\begin{equation}
\tau_{X^nB^n}
\coloneqq
\sum_{x^n\in\mathcal X^n}
p_{X^n}(x^n)
|x^n\rangle\!\langle x^n|
\otimes\rho_{B}^{x^n}.
  \label{eq:one-shot-tau}
\end{equation}
Proposition \ref{prop:one-shot-meta} follows as a corollary of Proposition \ref{prop:bayes-tests} stated later.

\begin{proposition}[One-shot c--q meta-converse]
\label{prop:one-shot-meta}
For every $n\ge 1$ and $\epsilon\in[0,1)$,
\begin{equation}
  \log M^*(n,\epsilon,\Gamma,V)
  \le
  \sup_{p_{X^n}\in\cP_{\Gamma,V}^{(n)}}
  \inf_{\sigma_{B^n}\in\cS(B^n)}
  D_h^\epsilon\!\left(
  \tau_{X^nB^n}\middle\|
  \tau_{X^n}\otimes\sigma_{B^n}
  \right),
  \label{eq:one-shot-meta}
\end{equation}
where $\cP_{\Gamma,V}^{(n)}$ is the set of distributions
$p_{X^n}$ satisfying
\eqref{eq:mean-constraint}--\eqref{eq:variance-constraint}. 
\end{proposition}

\textit{Connection with the maximum formulation.}
For every fixed input law $p$ on $\cX$, let
$\tau_{XB}=\sum_xp(x)|x\rangle\!\langle x|\otimes\rho_B^x$.
For every reference state $\sigma_B$, $\epsilon\in[0,1)$, and
$0<\mu<1-\epsilon$, the convention in \eqref{eq:Dh-def} gives
\begin{equation}
  D_h^\epsilon\!\left(
  \tau_{XB}\middle\|\tau_X\otimes\sigma_B
  \right)
  \le
  \max_{x:p(x)>0}
  D_h^{\epsilon+\mu}\!\left(
  \rho_B^x\middle\|\sigma_B
  \right)
  +\log\frac{\epsilon+\mu}{\mu}.
  \label{eq:joint-to-max}
\end{equation}
The proof of \eqref{eq:joint-to-max} is omitted since we do not use this result. Nevertheless, we note that passing to the maximum is an additional relaxation
of the averaged testing problem. Applying \eqref{eq:joint-to-max} at
blocklength $n$ in Proposition~\ref{prop:one-shot-meta}, enlarging the
maximum to all input sequences, and optimizing the reference state
recovers the converse formulation of \cite[Proposition~5]{TomamichelTan2015}
in our divergence convention.\footnote{The divergence in
\cite[Eq.~(15)]{TomamichelTan2015} equals $D_h^\alpha+\log(1-\alpha)$ in our notation.}

\begin{remark}[Mixture references and conditional testing]
\label{prob_ident}
A natural reference state in the blocklength-$n$ version of
\eqref{eq:one-shot-meta} is
\begin{align}
  \sigma_{B^n}
  &=
  \frac12(\rho_B^\star)^{\otimes n}
  +\frac{1}{2|\cP_n(\cX)|}
    \sum_{t\in\cP_n(\cX)}(\rho_B^t)^{\otimes n}.
  \label{eq:state-not-used}
\end{align}
This is analogous to the mixture in
\cite[Eq.~(105)]{TomamichelTan2015}, which itself is inspired by the form of the classical
mixture of Hayashi \cite[p.~4961]{Hayashi2009}. The finite-alphabet second-order converse analysis in \cite[Proposition~23]{TomamichelTan2015} involves quantities of the form
\begin{equation}
  \max_{x^n\in\cX^n}
  D_h^{\epsilon+\mu}
  \!\left(\rho_B^{x^n}\middle\|\sigma_{B^n}\right),
  \qquad 0<\mu<1-\epsilon.
  \label{39ign}
\end{equation}
For each fixed codeword $x^n$, the argument selects a suitable product component from \eqref{eq:state-not-used} using the fact that 
\[
  \sigma\ge w\omega
  \quad\Longrightarrow\quad
  D_h^\epsilon(\rho\|\sigma)
  \le D_h^\epsilon(\rho\|\omega)+\log(1/w),
  \qquad w>0,
\]
which follows from \cite[Lemma~1]
{TomamichelTan2015}.
Since $\rho_B^{x^n}$ is already a product state, both states
in the resulting comparison are product states. The
Nussbaum--Szko\l{}a construction then gives classical product
distributions: their log-likelihood ratio is a sum of
independent random variables.
This is the structure needed for the Berry--Esseen analysis. 

Our additional requirement is to retain the probabilities
$p_{X^n}(x^n)$ with which codewords are transmitted, since
these determine the mean and variance of the codeword cost.
The maximum in \eqref{39ign} discards these probabilities.
Proposition~\ref{prop:one-shot-meta} retains them by testing
the joint input--output state. However, analogously selecting a product component for each codeword does not turn the joint problem in \eqref{eq:one-shot-meta}
into a single product-state problem: the joint state still
includes the random codeword, whose symbols need not be
independent. The product structure is available after fixing
$x^n$, so we must analyze the tests separately for each
codeword while preserving their averaging probabilities. Proposition~\ref{prop:bayes-tests} provides precisely this
formulation. We use these codeword-dependent tests to select the type-output
product before applying the Nussbaum--Szko\l{}a reduction.
The resulting lower bounds on the conditional decoding errors
are then averaged with the original probabilities
$p_{X^n}(x^n)$, retaining the cost distribution needed for the
mean--variance constraints. 
\end{remark}

Proposition~\ref{prop:bayes-tests} makes the decoder-induced tests underlying Proposition~\ref{prop:one-shot-meta} explicit for each codeword.
It converts the decoder of an arbitrary
stochastic code into a family of codeword-indexed binary hypothesis tests. These tests retain the code's average decoding
success and give a $1/M$ average acceptance probability against
every fixed reference state, with both averages taken under the
original input law $p_{X^n}$. 

\begin{proposition}[Decoder-induced codeword tests]
\label{prop:bayes-tests}
Consider an $(n,M)$ stochastic code from Definition \ref{nMcodedef}, let $p_{X^n|M_0}$ denote its encoder, let $(Q_m)_{m=1}^M$ denote its decoding POVM, let $\bar P_{\mathrm e}$ be its average error probability as defined in \eqref{eq:avg_err_prob}, and let $p_{X^n}$ be its induced input marginal as defined in \eqref{49hnh}. For every $x^n$ with $p_{X^n}(x^n)>0$, define the posterior
\begin{equation}
  p(m|x^n)
  \coloneqq
  \frac{M^{-1}p_{X^n|M_0}(x^n|m)}{p_{X^n}(x^n)}
\end{equation}
and the operator 
\begin{equation}
  \Lambda_{x^n}
  \coloneqq
  \sum_{m=1}^Mp(m|x^n)Q_m.
  \label{eq:Lambda-x}
\end{equation}
For zero-probability $x^n$, choose any $\Lambda_{x^n}$ satisfying $0\le\Lambda_{x^n}\le\one$. Then $0\le\Lambda_{x^n}\le\one$ for all $x^n$, and
\begin{equation}
  \sum_{x^n}p_{X^n}(x^n)
  \operatorname{Tr}[\Lambda_{x^n}\rho_B^{x^n}]
  =1- \bar P_{\mathrm e}.
  \label{eq:bayes-success}
\end{equation}
Moreover, for every state $\sigma_{B^n}$,
\begin{equation}
  \sum_{x^n}p_{X^n}(x^n)
  \operatorname{Tr}[\Lambda_{x^n}\sigma_{B^n}]
  =\frac1M.
  \label{eq:bayes-beta-average}
\end{equation}
\end{proposition}

These tests combine into the joint test
\[
  \Lambda_{X^nB^n}
  \coloneqq
  \sum_{x^n}|x^n\rangle\!\langle x^n|
  \otimes\Lambda_{x^n}.
\]
By \eqref{eq:bayes-success} and
\eqref{eq:bayes-beta-average}, its acceptance probabilities
under $\tau_{X^nB^n}$ and
$\tau_{X^n}\otimes\sigma_{B^n}$ are
$1-\bar P_{\mathrm e}$ and $1/M$, respectively.
Thus, whenever $\bar P_{\mathrm e}\le\epsilon$, it is a
feasible test for the joint hypothesis-testing problem in
Proposition~\ref{prop:one-shot-meta}. Consequently,
\[
  \beta_\epsilon\!\left(
  \tau_{X^nB^n}\middle\|\tau_{X^n}\otimes\sigma_{B^n}
  \right)\le\frac1M,
\]
so the corresponding hypothesis-testing divergence is at least $\log M$
for every reference state. Taking the infimum over reference states and
the supremum over feasible input laws proves \eqref{eq:one-shot-meta}, establishing Proposition~\ref{prop:one-shot-meta}.
Individual conditional
decoding errors may exceed $\epsilon$; the requirement
applies to their average. For the subsequent analysis, we
choose $\sigma_{B^n}$ to be the universal type-output state
introduced in \eqref{eq:universal-state} below. Lemma \ref{lem:component-domination} then allows us to transfer acceptance-probability bounds from this universal state to the product state associated with each codeword's type.

\subsection{Universal type-output state}

Define the state $\sigma_{B^n}^{\mathrm{univ}}$ already put forward in \eqref{eq:universal-state-intro}:
\begin{equation}
  \sigma_{B^n}^{\mathrm{univ}}
  \coloneqq
  \frac1{|\cP_n(\cX)|}
  \sum_{t\in\cP_n(\cX)}(\rho_B^t)^{\otimes n}.
  \label{eq:universal-state}
\end{equation}

\begin{lemma}[Component domination]
\label{lem:component-domination}
For every type $t\in\cP_n(\cX)$,
\begin{equation}
  \sigma_{B^n}^{\mathrm{univ}}
  \ge
  \frac1{|\cP_n(\cX)|}(\rho_B^t)^{\otimes n}.
  \label{eq:component-domination}
\end{equation}
Consequently, for every $0\le Q\le\one$,
\begin{equation}
  \operatorname{Tr}[Q(\rho_B^t)^{\otimes n}]
  \le
  |\cP_n(\cX)|\operatorname{Tr}[Q\sigma_{B^n}^{\mathrm{univ}}].
  \label{eq:component-trace-domination}
\end{equation}
\end{lemma}

\begin{proof}
The difference between the left side of \eqref{eq:component-domination} and its displayed component is the positive-semidefinite sum of all remaining components.  Taking the trace after multiplication by $Q\ge0$ gives \eqref{eq:component-trace-domination}.
\end{proof}

The next lemma uses an upper bound on the probability of the \(Q\)
outcome under the type-dependent tensor-power state $(\rho_B^t)^{\otimes n}$ to derive a lower bound
on the probability of the complementary outcome under \(\rho_B^{x^n}\),
for every \(x^n\) of type \(t\). In particular, the lower bound in terms of the Gaussian CDF is uniform over every
real testing threshold, which allows us to retain explicit remainder
terms in the converse.

\begin{lemma}[Typewise Gaussian hypothesis-testing bound]
\label{lem:test-component}
\label{lem:quantitative-type-test}
Under Assumption~\ref{ass:regular}, there exist constants
$K_1,K_2<\infty$ and a neighborhood $\mathcal U$ of $P^\star$ such that
the following statements hold for all $n\ge2$. Let $L_n \in \mathbb{R}$, let $t$ be an $n$-type,
$x^n\in\mathcal T_t$, and suppose that $0\le Q\le\one$ satisfies
\begin{equation}
 \operatorname{Tr}[Q(\rho_B^t)^{\otimes n}]\le e^{-L_n}.
 \label{eq:test-beta-bound}
\end{equation}
Let $S_{n,t}$ be the sum of the independent Nussbaum--Szko\l{}a log
likelihoods for the product pair
$(\rho_B^{x^n},(\rho_B^t)^{\otimes n})$ as defined in \eqref{eq:NS-sum}. Then
\begin{equation}
 1-\operatorname{Tr}[Q\rho_B^{x^n}]
 \ge\Prb\{S_{n,t}\le L_n-K_1\log(n+1)\}-3n^{-2}.
 \label{eq:quantitative-test-cdf}
\end{equation}
In particular, if $t\in\mathcal U$, then
\begin{equation}
 1-\operatorname{Tr}[Q\rho_B^{x^n}]
 \ge
 \PhiG\!\left(
 \frac{L_n-nI(t,\mathcal N)-K_1\log(n+1)}
      {\sqrt{nV(t,\mathcal N)}}\right)-\frac{K_2}{\sqrt n}.
 \label{eq:test-error-local}
\end{equation}
Both bounds are uniform in the real threshold $L_n$.
\end{lemma}

As we will see in the next section, Proposition~\ref{prop:bayes-tests}
and Lemma~\ref{lem:component-domination} produce an upper bound of the
form in \eqref{eq:test-beta-bound} with $Q=\Lambda_{x^n}$.
Lemma~\ref{lem:test-component} then turns that bound into a lower bound
on the conditional decoding error probability. For types close to
$P^\star$, we use \eqref{eq:test-error-local}; for the
remaining types, we use \eqref{eq:quantitative-test-cdf} and the
uniform second-moment bound in the proof of
Proposition~\ref{prop:uniform-qht}.

\section{Proof of the converse part of the main theorem \label{sec:converse_proof}}

We first prove a finite-blocklength lower bound on the error probability.
It gives both the converse part of the expansion
\eqref{eq:rate-expansion-main} and the lower bound for
\eqref{eq:error-form-main}. Throughout this section, we write
\begin{equation}
 \kappa_V\coloneqq\frac{\lambda^2V}{\cqV(\Gamma)}.
\end{equation}

\begin{proposition}[Quantitative converse]
\label{prop:quantitative-converse}
Let Assumption \ref{ass:regular} hold and let $V > 0$. Then for all $T>0$, there exist constants $0<A_T,B_T<\infty$ such that,
for all sufficiently large $n$, every $(n,M_n)$ code obeying the $(\Gamma, V)$ mean and variance
cost constraints satisfies
\begin{equation}
 \bar P_{\mathrm e}^{(n)}
 \ge
 \mathcal K\!\left(
 \frac{r}{\sqrt{\cqV(\Gamma)}}-\frac{A_T\log(n+1)}{\sqrt n},\kappa_V\right)
 -\frac{B_T}{\sqrt n}
 \label{eq:quantitative-converse}
\end{equation}
whenever
\begin{equation}
\log M_n \geq nC(\Gamma)+r\sqrt n + 2\log n+|\cX|\log(n+1).
 \label{eq:quantitative-converse-threshold}
\end{equation}
and $|r|\le T$. 
\end{proposition}

We fix $T>0$, $n\ge2$, an $(n, M_n)$ code, and a real number $r$ satisfying
the hypotheses of Proposition~\ref{prop:quantitative-converse}.
We denote the induced input marginal from \eqref{49hnh} by
\[
 p_n(x^n)=\frac1{M_n}\sum_{m=1}^{M_n}p_{X^n|M_0}(x^n|m).
\]
The first four steps below prove Proposition \ref{prop:quantitative-converse}; the final two steps
convert it into the converse statements of Theorem~\ref{thm:main}.
All constants and lower bounds on $n$ may depend on the fixed channel,
$\Gamma$, $V$, and $T$, but not on the code, the type, or the choice
of $r\in[-T,T]$.

\subsection{Step 1: construct codeword tests and select the type component}

We apply Proposition~\ref{prop:bayes-tests} with the universal state
from \eqref{eq:universal-state}, namely,
\[
 \sigma_{B^n}^{\mathrm{univ}}
 =\frac1{|\cP_n(\cX)|}
   \sum_{t\in\cP_n(\cX)}(\rho_B^t)^{\otimes n}.
\]
This gives tests $0\le\Lambda_{x^n}\le\one$ satisfying
\begin{align}
 \E_{p_n}\Tr[\Lambda_{X^n}\rho_B^{X^n}]
 &=1-\bar P_{\mathrm e}^{(n)},
 \label{eq:conv-success-average}\\
 \E_{p_n}\Tr[\Lambda_{X^n}\sigma_{B^n}^{\mathrm{univ}}]
 &=\frac1{M_n}.
 \label{eq:conv-beta-average}
\end{align}
Define
\begin{equation}
 b_n(x^n)\coloneqq
 \Tr[\Lambda_{x^n}\sigma_{B^n}^{\mathrm{univ}}].
\end{equation}
Markov's inequality implies that
\begin{align}
 p_n\!\left\{x^n:b_n(x^n)>\frac{n^2}{M_n}\right\}
 &\le\frac{M_n}{n^2}\E_{p_n}[b_n(X^n)]
 =\frac1{n^2}.
 \label{eq:markov-beta}
\end{align}
Let $\mathcal{G}_n$ denote the set of ``good'' sequences for which the complementary event holds:
\begin{equation}
 \mathcal G_n\coloneqq
 \left\{x^n\in\cX^n:b_n(x^n)\le\frac{n^2}{M_n}\right\}.
 \label{goodset}
\end{equation}
Thus 
\begin{equation}
 p_n(\mathcal G_n)\ge1-\frac1{n^2}.
 \label{eq:G-prob}
\end{equation}
Define 
\begin{equation}
 L_n\coloneqq nC(\Gamma)+r\sqrt n
 \le\log M_n-2\log n-|\cX|\log(n+1),
 \label{eq:Ln-def}
\end{equation}
where the inequality in \eqref{eq:Ln-def} follows from \eqref{eq:quantitative-converse-threshold}. For $x^n\in\mathcal G_n$ of type $t=t_{x^n}$,
Lemma~\ref{lem:component-domination} implies that
\begin{align}
 \Tr[\Lambda_{x^n}(\rho_B^t)^{\otimes n}]
 &\le |\cP_n(\cX)|
       \Tr[\Lambda_{x^n}\sigma_{B^n}^{\mathrm{univ}}]
       \notag\\
 &\le (n+1)^{|\cX|}\frac{n^2}{M_n} \notag \\
 &\le\exp(-L_n).
 \label{eq:component-beta-conv}
\end{align}
Here we used $x^n\in\mathcal G_n$ and the type-count bound
$|\cP_n(\cX)|\le(n+1)^{|\cX|}$ in the second inequality, and
\eqref{eq:Ln-def} in the last inequality above.

Define
\begin{equation}
 \varepsilon_n(x^n)\coloneqq
 1-\Tr[\Lambda_{x^n}\rho_B^{x^n}].
 \label{eq:enx}
\end{equation}
By the construction in Proposition~\ref{prop:bayes-tests}, this is
the decoding error probability conditional on $X^n=x^n$ whenever $p_n(x^n)>0$.
The average-success identity \eqref{eq:conv-success-average} gives
\begin{equation}
 \bar P_{\mathrm e}^{(n)}=\E_{p_n}[\varepsilon_n(X^n)].
 \label{eq:avg-e-en}
\end{equation}
We next use \eqref{eq:component-beta-conv} to bound
$\varepsilon_n(x^n)$ in terms of the codeword cost.

\subsection{Step 2: express the testing threshold in terms of cost}

For a sequence $x^n$ of type $t$, its normalized cost is
$\costbar(x^n)=\sum_x t(x)c(x)$. We recall the cost displacement and
supporting-line deficit from \eqref{eq:cost-displacement} and
\eqref{eq:supporting-deficit}:
\begin{align*}
 g(t)&=\sum_x t(x)c(x)-\Gamma=\costbar(x^n)-\Gamma,\\
 F(t)&=C(\Gamma)+\lambda g(t)-I(t,\mathcal N)\ge0.
\end{align*}
The nonnegativity follows from the supporting-line inequality
\eqref{eq:I-supporting-line}, which for this type is as follows:
\begin{equation}
 I(t,\mathcal N)
 \le C(\Gamma)+\lambda\bigl(\costbar(x^n)-\Gamma\bigr).
 \label{eq:type-I-support}
\end{equation}
We express the cost contribution on the second-order scale by defining
\begin{equation}
 Z_n(x^n)\coloneqq
 \frac{r+\sqrt n\lambda(\Gamma-\costbar(x^n))}
      {\sqrt{\cqV(\Gamma)}}.
 \label{eq:Zn-def}
\end{equation}
Rearranging the definition of $F(t)$ and substituting it into the
definition of $L_n$ in \eqref{eq:Ln-def}, we obtain
\begin{align}
 L_n-nI(t,\mathcal N)
 &=r\sqrt n-n\lambda g(t)+nF(t)\notag\\
 &=\sqrt{n\cqV(\Gamma)}\,Z_n(x^n)+nF(t),
 \label{eq:threshold-gap}
\end{align}
where the second equality above uses \eqref{eq:Zn-def}. 

\subsection{Step 3: bound the conditional error uniformly over types}

We will prove that, for all $x^n\in\mathcal G_n$,
\begin{equation}
 \varepsilon_n(x^n)\ge
 \PhiG\!\left(Z_n(x^n)-\frac{A_T\log(n+1)}{\sqrt n}\right)
 -\frac{B_T}{\sqrt n}.
 \label{eq:quantitative-converse-pointwise}
\end{equation}
We first use the Gaussian testing bound for types near $P^\star$,
and then use a capacity gap and a second-moment bound for the
remaining types.

\textit{Types close to $P^\star$:}
We choose a fixed neighborhood
$\mathcal U=\{P\in\cP(\cX):\|P-P^\star\|_1<\beta\}$ on which
Lemmas~\ref{lem:V-continuity} and~\ref{lem:test-component} apply.
Since $V(P^\star,\mathcal N)=\cqV(\Gamma)>0$, we may choose
$\beta>0$ small enough such that
\begin{equation}
 \frac12\cqV(\Gamma)\le V(t,\mathcal N)\le2\cqV(\Gamma),
 \qquad \forall t\in\mathcal U.
 \label{eq:converse-local-variance}
\end{equation}
For $x^n$ with type $t\in\mathcal U$, we apply Lemma~\ref{lem:test-component} with
$Q=\Lambda_{x^n}$. The acceptance bound
\eqref{eq:component-beta-conv} satisfies the condition  \eqref{eq:test-beta-bound} in Lemma \ref{lem:test-component}. Hence, \eqref{eq:test-error-local} in Lemma \ref{lem:test-component} implies that
\begin{align}
 \varepsilon_n(x^n)
 &\ge\PhiG\!\left(
 \frac{L_n-nI(t,\mathcal N)-K_1\log(n+1)}
      {\sqrt{nV(t,\mathcal N)}}\right)-\frac{K_2}{\sqrt n}.
 \label{eq:converse-local-gaussian}
\end{align}
We now compare the argument of the Gaussian CDF above with $Z_n(x^n)$. Using \eqref{eq:threshold-gap}, we obtain  
\begin{align}
&\frac{L_n-nI(t,\mathcal N)-K_1\log(n+1)}
{\sqrt{nV(t,\mathcal N)}}-Z_n(x^n)\\[4pt]
&\quad=
\frac{
\sqrt n\,F(t)
+Z_n(x^n)\left(
\sqrt{V_{\mathrm{cq}}(\Gamma)}
-\sqrt{V(t,\mathcal N)}
\right)
-\dfrac{K_1\log(n+1)}{\sqrt n}
}
{\sqrt{V(t,\mathcal N)}}. \label{405vhyw}
\end{align}
Lemma~\ref{lem:V-continuity} and
Lemma~\ref{lem:quantitative-stability} provide constants
$K_{\mathrm L},K_{\mathrm S}<\infty$ such that
\begin{align*}
 \left|\sqrt{V(t,\mathcal N)}-\sqrt{\cqV(\Gamma)}\right|
 &\le K_{\mathrm L}\|t-P^\star\|_1,\\
 \|t-P^\star\|_1
 &\le K_{\mathrm S}\bigl(\sqrt{F(t)}+|g(t)|\bigr).
\end{align*}
Thus, with $K_0=K_{\mathrm L}K_{\mathrm S}$, we have
\begin{equation}
 \left|\sqrt{V(t,\mathcal N)}-\sqrt{\cqV(\Gamma)}\right|
 \le K_0\bigl(\sqrt{F(t)}+|g(t)|\bigr).
 \label{eq:converse-variance-stability}
\end{equation}
Also, rearranging \eqref{eq:Zn-def} and using $|r|\le T$
give us 
\begin{equation}
 \left|\costbar(x^n)-\Gamma \right| = |g(t)|
 =\frac{\left|r-\sqrt{\cqV(\Gamma)}Z_n(x^n)\right|}{\lambda\sqrt n}
 \le\frac{T+\sqrt{\cqV(\Gamma)}|Z_n(x^n)|}{\lambda\sqrt n}.
 \label{eq:converse-cost-displacement}
\end{equation}

We first consider the central range
$|Z_n(x^n)|\le4\sqrt{\log(n+1)}$. We use
\eqref{eq:converse-variance-stability} to obtain
\begin{align}
 &\sqrt nF(t)+Z_n(x^n)
       \bigl(\sqrt{\cqV(\Gamma)}-\sqrt{V(t,\mathcal N)}\bigr) \notag \\
 &\qquad\ge\sqrt nF(t)-K_0|Z_n(x^n)|\sqrt{F(t)}
                   -K_0|Z_n(x^n)|\,|g(t)|. \label{4t8ighjbj}
\end{align}
The first two terms on the right can be bounded by completing the square:
\begin{align*}
 \sqrt nF(t)-K_0|Z_n(x^n)|\sqrt{F(t)}
 &=\sqrt n\left(\sqrt{F(t)}-
             \frac{K_0|Z_n(x^n)|}{2\sqrt n}\right)^2
   -\frac{K_0^2Z_n(x^n)^2}{4\sqrt n}\\
 &\ge-\frac{K_0^2Z_n(x^n)^2}{4\sqrt n}.
\end{align*}
Substituting the above lower bound as well as the upper bound 
\eqref{eq:converse-cost-displacement} into \eqref{4t8ighjbj} and recalling \eqref{405vhyw}, we obtain
\begin{align}
 &\frac{L_n-nI(t,\mathcal N)-K_1\log(n+1)}
       {\sqrt{nV(t,\mathcal N)}}-Z_n(x^n)\notag\\
 &\quad\ge-
 \frac{K_0^2Z_n(x^n)^2/4
       +(K_0/\lambda)|Z_n(x^n)|
          \bigl(T+\sqrt{\cqV(\Gamma)}|Z_n(x^n)|\bigr)
       +K_1\log(n+1)}{\sqrt{nV(t,\mathcal N)}}
       \notag\\
 &\quad\ge-\frac{A_T\log(n+1)}{\sqrt n}
 \label{eq:variance-deficit-comparison}
\end{align}
for some constant $A_T$. For the last inequality, we used \eqref{eq:converse-local-variance},
$Z_n(x^n)^2\le16\log(n+1)$, and
$|Z_n(x^n)|\le4\log(n+1)$, where the latter follows from
$\log(n+1)\ge1$ for $n\ge2$. In particular, we may take
\begin{equation}
 A_T=\sqrt{\frac{2}{\cqV(\Gamma)}}
 \left(K_1+4K_0^2+
       \frac{4K_0T+16K_0\sqrt{\cqV(\Gamma)}}{\lambda}\right).
 \label{eq:converse-AR}
\end{equation}
Since $\PhiG$ is increasing, substituting
\eqref{eq:variance-deficit-comparison} into
\eqref{eq:converse-local-gaussian} proves
\eqref{eq:quantitative-converse-pointwise} in this range with
$B_T\ge K_2$.

For the two remaining ranges $Z_n(x^n)>4\sqrt{\log(n+1)}$ and $Z_n(x^n)<-4\sqrt{\log(n+1)}$, we use the Gaussian tail estimate
\[
 \PhiG(-u)=1-\PhiG(u)\le\exp(-u^2/2),\qquad u\ge0.
\]
If $Z_n(x^n)>4\sqrt{\log(n+1)}$, then $F(t)\ge0$, \eqref{eq:threshold-gap} and
\eqref{eq:converse-local-variance} imply
\begin{align*}
 \frac{L_n-nI(t,\mathcal N)-K_1\log(n+1)}
      {\sqrt{nV(t,\mathcal N)}}
 &\ge 2\sqrt{2\log(n+1)}
      -K_1\sqrt{\frac{2}{\cqV(\Gamma)}}
       \frac{\log(n+1)}{\sqrt n}\\
 &\ge\sqrt{2\log(n+1)}
\end{align*}
for sufficiently large $n$. Hence \eqref{eq:converse-local-gaussian}
gives $\varepsilon_n(x^n)\ge1-(n+1)^{-1}-K_2/\sqrt n$.
Because the Gaussian CDF in
\eqref{eq:quantitative-converse-pointwise} is at most one, this
proves that bound after increasing $B_T$ if necessary.
If $Z_n(x^n)<-4\sqrt{\log(n+1)}$, then we can prove \eqref{eq:quantitative-converse-pointwise} directly. Indeed, 
\[
 \PhiG\!\left(Z_n(x^n)-\frac{A_T\log(n+1)}{\sqrt n}\right)
 \le\PhiG\!\left(-4\sqrt{\log(n+1)}\right)
 \le(n+1)^{-8},
\]
and \eqref{eq:quantitative-converse-pointwise} follows
from $\varepsilon_n(x^n)\ge0$, again with a fixed choice of $B_T$.

\textit{Types bounded away from $P^\star$:}
For the neighborhood $\mathcal{U}$ chosen above, Lemma~\ref{lem:stability} gives
fixed $\eta,\Delta>0$ such that
\begin{equation}
 t\notin\mathcal U,\quad g(t)\le\eta
 \quad\Longrightarrow\quad
 I(t,\mathcal N)\le C(\Gamma)-\Delta.
 \label{eq:far-type-gap}
\end{equation}
We first consider these types. The definition of $L_n$ in \eqref{eq:Ln-def}, $|r|\le T$ and \eqref{eq:far-type-gap}
give
\begin{align*}
 L_n-K_1\log(n+1)-nI(t,\mathcal N)
 &\ge n\Delta-T\sqrt n-K_1\log(n+1)\\
 &\ge n\Delta/2
\end{align*}
for sufficiently large $n$. Recall that since the acceptance bound
\eqref{eq:component-beta-conv} satisfies the condition  \eqref{eq:test-beta-bound} in Lemma \ref{lem:test-component},  \eqref{eq:quantitative-test-cdf} in Lemma \ref{lem:test-component} gives us
\begin{align}
    \varepsilon_n(x^n)
 &\ge \Prb\{S_{n,t}\le L_n-K_1\log(n+1)\}-3n^{-2}\\
 &\geq \Prb\{S_{n,t} - nI(t,\mathcal N)\le n \Delta/2 \}-3n^{-2}. \label{jbe34hr4j}
\end{align}

Recall from the proof outline of
Proposition~\ref{prop:uniform-qht} that
$S_{n,t}=\sum_{i=1}^n L_i$, where the $L_i$ are
independent Nussbaum--Szko\l{}a log-likelihood ratios. For every nonempty subset $J\subseteq\cX$, define
$G_J\coloneqq\sum_{x\in J}\rho_B^x$ and let $\Pi_J$
be the projector onto $\supp(G_J)$.
Each $G_J$ is strictly positive on its support.
Since the fixed alphabet $\cX$ has only
$2^{|\cX|}-1$ nonempty subsets, the constant
\[
 \kappa\coloneqq
 \min_{\varnothing\ne J\subseteq\cX}
 \lambda_{\min}(G_J|_{\supp(G_J)})>0
\]
is well defined and independent of $n$ and $t$. Now let $t$ be any $n$-type and let
$A=\{x:t(x)>0\}$. Since $t(x)\ge1/n$ for
every $x\in A$,
\[
 \rho_B^t
 =\sum_{x\in A}t(x)\rho_B^x
 \ge\frac1n G_A
 \ge\frac{\kappa}{n}\Pi_A.
\]
Thus, every positive eigenvalue of $\rho_B^t$
is at least $\kappa/n$. Similarly, because $\cX$ and the output dimension
are finite, the positive eigenvalues of the
finitely many states $\rho_B^x$ have a common
lower bound $r_0>0$.
Consequently, the Nussbaum--Szko\l{}a
log-likelihood ratios
$L_{x,t}=\log r_{a|x}-\log s_{b|t}$
satisfy
\[
 |L_i|
 \le\log(1/r_0)+\log(n/\kappa)
 \le c\log(n+1)
\]
almost surely, where $c<\infty$ is independent
of $n$ and $t$. Hence, since $S_{n,t}=\sum_{i=1}^n L_i$, 
\[
 \E[S_{n,t}]=nI(t,\mathcal N),\qquad
 \Var(S_{n,t})
 =\sum_{i=1}^n\Var(L_i)
 \le c^2n\log^2(n+1).
\]
This establishes the required moment bound
uniformly over all $n$-types $t$.

Then Chebyshev's
inequality applied to \eqref{jbe34hr4j} yields
\begin{align}
 \varepsilon_n(x^n)
 &\ge 1-\frac{\Var(S_{n,t})}{(n\Delta/2)^2}-3n^{-2}\notag\\
 &\ge1-\frac{4c^2\log^2(n+1)}{n\Delta^2}-3n^{-2}.
 \label{eq:converse-far-error}
\end{align}
The subtracted terms are $O(n^{-1/2})$. This proves \eqref{eq:quantitative-converse-pointwise}
after increasing $B_T$ if necessary.

For the remaining types outside $\mathcal U$, we have $g(t)>\eta$.
Equation~\eqref{eq:Zn-def} then gives, for sufficiently large $n$,
\[
 Z_n(x^n)\le
 \frac{T-\lambda\eta\sqrt n}{\sqrt{\cqV(\Gamma)}}
 \le-\frac{\lambda\eta\sqrt n}{2\sqrt{\cqV(\Gamma)}}.
\]
Consequently, the Gaussian CDF in
\eqref{eq:quantitative-converse-pointwise} is at most
$\exp[-\lambda^2\eta^2n/(8\cqV(\Gamma))]$, so that the RHS of \eqref{eq:quantitative-converse-pointwise} is nonpositive for all sufficiently large $n$. Since 
$\varepsilon_n(x^n)\ge0$, the desired bound \eqref{eq:quantitative-converse-pointwise} follows in this case as well.

We have now covered every type. Since all constants used above are
uniform in the type and the codeword, one fixed $B_T$ makes
\eqref{eq:quantitative-converse-pointwise} valid throughout
$\mathcal G_n$.

\subsection{Step 4: average the pointwise bound}

We average \eqref{eq:quantitative-converse-pointwise} under the
original input law $p_n$. Outside $\mathcal G_n$, we use
$\varepsilon_n(x^n)\ge0$. Since $0\le\PhiG\le1$, extending the
Gaussian average from $\mathcal G_n$ to all codewords costs at most
$p_n(\mathcal G_n^c)\le n^{-2}$. We increase $B_T$ by one to absorb
this loss, using $n^{-2}\le n^{-1/2}$, and obtain
\begin{equation}
 \bar P_{\mathrm e}^{(n)}
 \ge\E_{p_n}\!\left[
 \PhiG\!\left(Z_n(X^n)-\frac{A_T\log(n+1)}{\sqrt n}\right)\right]
 -\frac{B_T}{\sqrt n},
 \label{eq:avg-lower-before-K}
\end{equation}

The mean-cost constraint $\E_{p_n}[\costbar(X^n)]\le\Gamma$ and
the definition of $Z_n$ give
\begin{align}
 \E_{p_n}[Z_n(X^n)]
 &=\frac{r+\sqrt n\lambda
       (\Gamma-\E_{p_n}[\costbar(X^n)])}{\sqrt{\cqV(\Gamma)}}
   \notag\\
 &\ge\frac{r}{\sqrt{\cqV(\Gamma)}}.
 \label{eq:Zn-mean}
\end{align}
Similarly, the variance constraint
$\Var_{p_n}(\costbar(X^n))\le V/n$ gives
\begin{align}
 \Var_{p_n}(Z_n(X^n))
 &=\frac{n\lambda^2}{\cqV(\Gamma)}
      \Var_{p_n}(\costbar(X^n))\notag\\
 &\le\frac{\lambda^2V}{\cqV(\Gamma)}=\kappa_V.
 \label{eq:Zn-var}
\end{align}
We now use the defining optimization problem in \eqref{eq:K-def}:
\[
 \mathcal K(a,v)
 =\inf_Z\bigl\{\E[\PhiG(Z)]:\E[Z]\ge a,\ \Var(Z)\le v\bigr\}.
\]
Subtracting $A_T\log(n+1)/\sqrt n$ from $Z_n(X^n)$ shifts its
mean by this amount and leaves its variance unchanged. The shifted
random variable is therefore feasible for the optimization below,
so
\begin{equation}
 \E_{p_n}\!\left[
 \PhiG\!\left(Z_n(X^n)-\frac{A_T\log(n+1)}{\sqrt n}\right)\right]
 \ge
 \mathcal K\!\left(
 \frac{r}{\sqrt{\cqV(\Gamma)}}-\frac{A_T\log(n+1)}{\sqrt n},
 \kappa_V\right).
 \label{eq:K-apply-conv}
\end{equation}
Combining this with \eqref{eq:avg-lower-before-K} proves
Proposition~\ref{prop:quantitative-converse}.

\subsection{Step 5: derive the rate converse}

We now prove the rate converse. By the definition of
$r^*(\epsilon,\Gamma,V)$ in \eqref{eq:r-star} and the continuity
and strict monotonicity of $\mathcal{K}$ established in
Proposition~\ref{prop:K-properties}, we have 
\[
 \mathcal K\!\left(
 \frac{r^*(\epsilon,\Gamma,V)}{\sqrt{\cqV(\Gamma)}},\kappa_V\right)
 =\epsilon.
\]
The lower-slope estimate \eqref{-9lkk} in Proposition~\ref{prop:K-properties}
therefore gives a constant $m_\epsilon>0$ such that
\begin{equation}
 \mathcal K\!\left(
 \frac{r^*(\epsilon,\Gamma,V)}{\sqrt{\cqV(\Gamma)}}+h,\kappa_V\right)
 \ge\epsilon+m_\epsilon h,
 \qquad 0\le h\le1.
 \label{eq:converse-K-lower-slope}
\end{equation}
We fix $T>|r^*(\epsilon,\Gamma,V)|+1$ and choose
\[
 H>|\cX|+2+A_T\sqrt{\cqV(\Gamma)}.
\]
Consider an $(n, M_n)$ code satisfying the mean and variance cost constraints with
\begin{equation} 
 \log M_n\ge nC(\Gamma)+\sqrt n\,r^*(\epsilon,\Gamma,V)
                         +H\log(n+1). \label{28hmbhkf}
\end{equation}
We apply Proposition~\ref{prop:quantitative-converse} with
\[
 r_n=r^*(\epsilon,\Gamma,V)
       +\frac{(H-|\cX|-2)\log(n+1)}{\sqrt n}
\]
in place of $r$. 
With
\[
 c_0\coloneqq
 \frac{H-|\cX|-2}{\sqrt{\cqV(\Gamma)}}-A_T>0,
\]
the first argument of $\mathcal K$ in the resulting bound is
$r^*(\epsilon,\Gamma,V)/\sqrt{\cqV(\Gamma)}
+c_0\log(n+1)/\sqrt n$.
The increment $c_0\log(n+1)/\sqrt n$ belongs to $[0,1]$ for all
sufficiently large $n$. Hence
\eqref{eq:converse-K-lower-slope} yields
\[
 \bar P_{\mathrm e}^{(n)}
 \ge\epsilon+
 \frac{m_\epsilon c_0\log(n+1)-B_T}{\sqrt n}
 >\epsilon
\]
for sufficiently large $n$.
We thus conclude that, for
all sufficiently large $n$,
\begin{equation}
 \log M^*(n,\epsilon,\Gamma,V)
 \le nC(\Gamma)+\sqrt n\,r^*(\epsilon,\Gamma,V)+H\log(n+1).
 \label{eq:quantitative-rate-converse}
\end{equation}
This proves the converse part of \eqref{eq:rate-expansion-main}.

\subsection{Step 6: derive the error converse}

We now prove the error converse in \eqref{eq:error-form-main} for a sequence of codes satisfying
the cost constraints and
\begin{equation}
 \log M_n=nC(\Gamma)+r\sqrt n+O(\log n),
 \label{eq:converse-rate-assump}
\end{equation}
where $r\in\mathbb R$ is fixed. In Proposition \ref{prop:quantitative-converse}, we choose its parameter $r$ to be equal to 
\begin{equation}
 r_n\coloneqq
 \frac{\log M_n-2\log n-|\cX|\log(n+1)-nC(\Gamma)}{\sqrt n}
 \label{eq:rn-def}
\end{equation}
so that the code-size condition
\eqref{eq:quantitative-converse-threshold} holds with equality.
By \eqref{eq:converse-rate-assump},
$r_n=r+O(\log n/\sqrt n)$. Thus, for all fixed $T>|r|+1$, we have
$|r_n|\le T$ for all sufficiently large $n$, and
Proposition~\ref{prop:quantitative-converse} applies with $r_n$ and gives
\begin{equation}
 \bar P_{\mathrm e}^{(n)}
 \ge\mathcal K\!\left(
 \frac{r_n}{\sqrt{\cqV(\Gamma)}}
 -\frac{A_T\log(n+1)}{\sqrt n},\kappa_V\right)
 -\frac{B_T}{\sqrt n}.
 \label{eq:converse-error-at-rn}
\end{equation}
Then property~\ref{krv3} of Proposition~\ref{prop:K-properties} gives
\begin{equation}
 |\mathcal K(a,v)-\mathcal K(b,v)|
 \le\frac{|a-b|}{\sqrt{2\pi}}.
 \label{eq:converse-K-Lipschitz}
\end{equation}
The first argument of $\mathcal K$
in \eqref{eq:converse-error-at-rn} differs from
$r/\sqrt{\cqV(\Gamma)}$ by $O(\log n/\sqrt n)$. Combining
\eqref{eq:converse-error-at-rn} with the Lipschitz bound
\eqref{eq:converse-K-Lipschitz}, we obtain
\begin{equation}
 \bar P_{\mathrm e}^{(n)}
 \ge\mathcal K\!\left(
 \frac{r}{\sqrt{\cqV(\Gamma)}},\kappa_V\right)
 -O\!\left(\frac{\log n}{\sqrt n}\right).
 \label{eq:converse-error-final}
\end{equation}
For each prescribed sequence $M_n(r)$ in Theorem~\ref{thm:main},
the remainder is uniform over all admissible codes of each size.
Taking the infimum over these codes therefore proves the lower
bound in \eqref{eq:error-form-main}.

\section{Achievability tools \label{sec:achievability-tools}}

We begin with several results used in our achievability proof. 

\subsection{A two-message auxiliary code}

We first consider the auxiliary problem of transmitting a label $J\in\{1,2\}$ over $\ell_n$ uses of the same c--q channel. We construct a deterministic encoder and a two-outcome decoding POVM, and denote the resulting auxiliary communication scheme by $\mathcal{A}_{\ell_n,2}$. The error guarantee will hold separately for each transmitted label and therefore applies to any distribution of $J$. We do not require $\mathcal{A}_{\ell_n,2}$ itself to satisfy the $(\Gamma,V)$ cost constraint.

\begin{lemma}[Two-message auxiliary code]
\label{lem:header}
Suppose $V_{\mathrm{cq}}(\Gamma)>0$.
For every sequence of positive integers $\ell_n\to\infty$, there exists a sequence of codes $(\mathcal{A}_{\ell_n,2})_{n\ge1}$ whose maximal error
$\delta_n\coloneqq \max_{j\in\{1,2\}}\Pr\{\widehat J\ne j\mid J=j\}$ satisfies
$\delta_n\le e^{-a_h\ell_n}$ for a channel-dependent constant $a_h>0$.
For each label $j$, the total cost of its transmitted sequence is deterministic
and lies in $[0,\ell_nc_{\max}]$.
\end{lemma}

\begin{proof}
Since $V_{\mathrm{cq}}(\Gamma)>0$, there exist input letters $x_1,x_2\in\mathcal X$ such that $\rho_B^{x_1} \neq \rho_B^{x_2}$. Hence, some two-outcome measurement $\{T,I-T\}$ satisfies
\[
  u_1\coloneqq \Tr[T\rho_B^{x_1}]
  >u_2\coloneqq \Tr[T\rho_B^{x_2}],
\]
after interchanging the labels if necessary. 
The result then follows from classical
binary hypothesis testing.
\end{proof}

\begin{remark}
This auxiliary code will later serve as a \emph{header}, meaning an initial
block of a longer code. Choosing $\ell_n\to\infty$ with
$\ell_n=o(\sqrt n)$ makes its error vanish while its length and total cost
are negligible on the second-order scale. In particular,
$\ell_n=\lceil L_h\log n\rceil$ with $a_hL_h\ge2$ gives
$\delta_n\le n^{-2}$, as used in Section~\ref{sec:achievability-proof}.
\end{remark}

\subsection{Comparison with the classical DMC construction}

In this section, we highlight a key difference between our c--q achievability construction and the classical DMC construction~\cite[Sec. VI]{DMC_mean_var}. Both achievability constructions use an optimizer of the scalar Gaussian moment problem \eqref{eq:K-def} to
specify $J$ nearby cost levels and their associated probabilities $p_1, \ldots, p_J$, but they
implement these probabilities differently. Recall that the guarantee $J \leq 3$ was proven in \cite{DMC_mean_var}, whereas we proved here that $J = 2$ is necessary and sufficient whenever the variance allowance in \eqref{eq:K-def} is positive.  

\paragraph{Classical: a single mixture ensemble across all messages}
In the classical DMC achievability proof of~\cite[Sec.~VI, after Eq.~(66)]{DMC_mean_var}, the block input distribution
is a mixture of uniform type-class distributions:
\[
  P_n(x^n)
  =\sum_{j=1}^J p_j\,
    \frac{\one\{x^n\in T_j\}}{|T_j|},
\]
where $T_j$ denotes the length-$n$ type class assigned to component
$j$. The random-coding construction generates every message's
codeword independently according to this same block distribution.
Equivalently, for each message, one independently chooses a component
with probabilities $p_j$ and then draws a codeword uniformly from its
type class. The numbers of messages assigned to the components are
therefore random in this ensemble, rather than prescribed in advance.

\paragraph{The present c--q construction: prescribed proportions and separate subcodes} We instead partition the
message set $\{1, \ldots, M_n \}$ into two classes with
$M_{j,n}=p_jM_n+O(1)$ messages in class $j\in\{1,2\}$. Each class is assigned a
constant-composition payload code of length $N_n$ whose codewords
belong to a type class $\mathcal{T}_{t_{j,n}}$. Thus, under a uniformly distributed message,
the class probabilities are the prescribed proportions
$q_{j,n}=M_{j,n}/M_n$, which converge to $p_j$. A short initial block of length $\ell_n$, called
the class-label header, communicates this label to the receiver,
which then applies the corresponding payload measurement.

Hence, the classical scheme uses a single mixture
ensemble, whereas our scheme realizes the mixture weights through
prescribed message proportions and combines separately constructed
constant-composition subcodes. The overall input and output laws,
averaged over the message classes, remain mixtures. The header lets
us analyze each payload code separately, rather than analyze one
coding construction against a mixture of generally noncommuting
type-class average output states. In the following, we state preliminary results useful for the second-order analysis of a single constant-composition payload code over $N$ channel uses, where $N = n - \ell_n$.

\subsection{Constant-composition c--q coding}

For an $N$-type $t$, define the uniform type-class average output
\begin{equation}
  \bar\rho_{B^N}^t
  \coloneqq
  \frac1{|\mathcal{T}_t|}\sum_{x^N\in\mathcal{T}_t}\rho_B^{x^N}. \label{type_class_avg_output_state}
\end{equation}

\begin{lemma}[Type-class average is dominated by the product average]
\label{lem:type-average-domination}
For every $N$-type $t$,
\begin{equation}
  \bar\rho_{B^N}^t
  \le
  (N+1)^{|\cX|}(\rho_B^t)^{\otimes N}.
  \label{eq:type-average-domination}
\end{equation}
\end{lemma}

\begin{proposition}[Constant-composition second-order achievability]
\label{prop:cc-achievability}
Let Assumption~\ref{ass:regular} hold. There exists a neighborhood
$\mathcal U$ of $P^\star$ such that, for every compact interval
$J\subset(0,1)$, there exists a constant $K_J<\infty$ with the following
property. For all sufficiently large $N$, every $N$-type
$t\in\mathcal U$, and every $\varepsilon\in J$, there exists an $(N, M)$ c--q code whose every codeword belongs to $\mathcal T_t$,
whose average error probability is at most $\varepsilon$, and whose
size satisfies
\begin{equation}
 \log M\ge NI(t,\mathcal N)
       +\sqrt{NV(t,\mathcal N)}\,\PhiG^{-1}(\varepsilon)
       -K_J\log N.
 \label{eq:cc-quantitative}
\end{equation}
In particular, let $t_N$ be a sequence of $N$-types such that
$t_N\to P^\star$, and let $M_N$ be a sequence of positive integers satisfying
\begin{equation}
  \frac{\log M_N-NI(t_N,\mathcal{N})}{\sqrt{NV(t_N,\mathcal{N})}}\to z\in\R.
  \label{eq:cc-rate-normalization}
\end{equation}
Then there exist \((N,M_N)\) c–q codes whose every codeword belongs to \(\mathcal T_{t_N}\) and whose average error probabilities satisfy
\begin{equation}
  \limsup_{N\to\infty}\bar P_{\mathrm e}^{(N)}\le\PhiG(z).
  \label{eq:cc-error-bound}
\end{equation}
\end{proposition}

\subsection{Distributions at nearby cost levels}

\begin{lemma}[Distributions at nearby cost levels]
\label{lem:local-cost-path}
Under Assumption~\ref{ass:regular}, there exist $\delta>0$ and
$L<\infty$ such that, for every $\gamma$ with $|\gamma-\Gamma|<\delta$,
there exists a distribution $P_\gamma$ satisfying
\begin{align}
 \E_{P_\gamma}[c(X)]&=\gamma,
 &\|P_\gamma-P^\star\|_1&\le L|\gamma-\Gamma|,\label{eq:local-path-cost}\\
 I(P_\gamma,\mathcal N)&=C(\Gamma)+\lambda(\gamma-\Gamma)
                       +O((\gamma-\Gamma)^2),\label{eq:local-path-information}\\
 V(P_\gamma,\mathcal N)&=\cqV(\Gamma)+O(|\gamma-\Gamma|).
 \label{eq:local-path-variance}
\end{align}
The constants in the two remainder terms are uniform over these $\gamma$.
\end{lemma}

\subsection{Approximating an input distribution by a type without exceeding its cost}

\begin{lemma}[Cost-safe type approximation]
\label{lem:type-approx}
For every distribution $P$ and every $N$, there is an $N$-type $t_N$ satisfying
\begin{align}
  \E_{t_N}[c(X)]&\le\E_P[c(X)],\label{eq:type-cost-safe}\\
  \norm{t_N-P}_1&\le\frac{2(|\cX|-1)}{N}.
  \label{eq:type-l1}
\end{align}
Consequently, uniformly over $P$,
\begin{equation}
  \left | I(t_N,\mathcal{N}) - I(P,\mathcal{N}) \right | = O\!\left(\frac{\log N}{N}\right).
  \label{eq:type-I-cont}
\end{equation}
\end{lemma}


\section{Proof of the achievability part of the main theorem}
\label{sec:achievability-proof}

Fix $r\in\mathbb R$ and $V>0$. For convenience, we write
\begin{equation}
 \kappa_V\coloneqq\frac{\lambda^2V}{\cqV(\Gamma)}.
\end{equation}
We first construct $(n, \widetilde M_n )$ codes with deterministic encoders satisfying the exact cost
constraints and having average error at most
$\mathcal K(r/\sqrt{\cqV(\Gamma)},\kappa_V)$, such that
\begin{equation}
 \log \widetilde M_n=nC(\Gamma)+\sqrt n\,r-O(\log n).
 \label{eq:ach-rate-goal}
\end{equation}

\subsection{Step 1: choose a scalar optimizer}

By Proposition~\ref{prop:K-properties},
let \(\pi_1<\pi_2\) be the support points of the unique minimizing distribution for the optimization problem in
$$\mathcal K\left(\frac{r}{\sqrt{\cqV(\Gamma)}},\kappa_V\right),$$ 
with probabilities \(p_1,p_2>0\). For convenience, define the random variable $L\in\{1,2\}$ by
$\Prb\{L=j\}=p_j$. Then 
\begin{align}
 \mathbb{E}[\pi_L]
 &=\frac{r}{\sqrt{\cqV(\Gamma)}},
 \label{eq:Pi-mean}\\
 \Var(\pi_L)&=\kappa_V,
 \label{eq:Pi-var}\\
 \mathbb{E}[\PhiG(\pi_L)]
 &=\mathcal K\!\left(\frac{r}{\sqrt{\cqV(\Gamma)}},\kappa_V\right).
 \label{eq:Pi-objective}
\end{align}
Further define 
\begin{equation}
 u_j\coloneqq\frac{r-\pi_j\sqrt{\cqV(\Gamma)}}{\lambda},
 \qquad j\in\{1,2\}.
 \label{eq:quantitative-cost-deviations}
\end{equation}
Then $\E[u_L]=0$ and $\Var(u_L)=V$.

We partition the message set into two classes. Class $j$ contains
an asymptotic fraction $p_j$ of the messages and uses a
constant-composition payload code. Its precise size is specified
in Step~5.

\subsection{Step 2: prescribe a target total cost for each message class}

Let $B\coloneqq2(|\cX|-1)c_{\max}$, and choose a fixed
$b>B/\sqrt V$. For sufficiently large $n$, let 
\begin{equation}
 \theta_n\coloneqq1-\frac b{\sqrt n}\in(0,1),
 \label{eq:quantitative-cost-targets}
\end{equation}
and prescribe the target total cost $n\gamma_{j,n}$ for class $j$, where
\begin{equation}
 \gamma_{j,n}\coloneqq\Gamma+\frac{\theta_nu_j}{\sqrt n}-\frac1n.
 \label{eq:gammajn}
\end{equation}
This means that $\gamma_{j,n}$ is the target cost per channel use for the full
length-$n$ codeword, including the class-label prefix introduced
later. Averaging \eqref{eq:gammajn} with the probabilities $p_j$ gives
\begin{equation}
 \mathbb{E}\left[\gamma_{L,n} \right ] =\Gamma-\frac1n.
 \label{eq:gamma-mean-slack}
\end{equation}
Likewise,
\begin{equation}
 \Var(\gamma_{L,n})=\frac{\theta_n^2}{n}\Var(u_L)
             =\frac{\theta_n^2V}{n}<\frac Vn.
 \label{eq:gamma-var-slack}
\end{equation}

\subsection{Step 3: reserve a short class-label prefix}

Choose a constant $\tau_h$ with $a_h \tau_h\ge2$, where $a_h$ is from
Lemma~\ref{lem:header}, and set
\begin{equation}
 \ell_n=\lceil \tau_h\log n\rceil,
 \qquad N_n=n-\ell_n.
 \label{eq:header-length}
\end{equation}
The first $\ell_n$ channel uses form a \emph{class-label prefix}, or
\emph{header}, identifying the class of the message. The remaining
$N_n$ channel uses form the \emph{payload}, which identifies the
message within that class.

By Lemma~\ref{lem:header}, there are two label codewords of length
$\ell_n$ with maximal label-decoding error $\delta_n\le n^{-2}$.
Let $h_{j,n}$ denote the deterministic total cost of the header for
class $j\in\{1,2\}$. Then
\begin{equation}
 0\le h_{j,n}\le\ell_nc_{\max}=O(\log n).
 \label{eq:header-cost}
\end{equation}
For the class-$j$ payload, define the target per-symbol cost
\begin{equation}
 \widehat\Gamma_{j,n}
 \coloneqq\frac{n\gamma_{j,n}-h_{j,n}}{N_n}.
 \label{eq:payload-gamma}
\end{equation}
Since $\gamma_{j,n}=\Gamma+O(n^{-1/2})$ and
$\ell_n,h_{j,n}=O(\log n)$,
\begin{equation}
 \widehat\Gamma_{j,n}=\Gamma+O(n^{-1/2}).
 \label{eq:payload-gamma-close}
\end{equation}
More precisely,
\begin{align}
 \lambda N_n(\widehat\Gamma_{j,n}-\Gamma)
 &=\sqrt n\,\theta_n\lambda u_j-\lambda
       +\lambda(\ell_n\Gamma-h_{j,n})\notag\\
 &=\sqrt n\,\lambda u_j+O(\log n).
 \label{eq:payload-gamma-expansion}
\end{align}
Henceforth, we assume $n$ sufficiently large that every
$\widehat\Gamma_{j,n}$ lies in the neighborhood of $\Gamma$ from
Lemma~\ref{lem:local-cost-path}.

\subsection{Step 4: choose a near-optimal type for each class payload}

For each $j$, choose $P_{j,n}\coloneqq P_{\widehat\Gamma_{j,n}}$
from Lemma~\ref{lem:local-cost-path} with $\gamma=\widehat\Gamma_{j,n}$. Thus
\begin{equation}
 \E_{P_{j,n}}[c(X)]=\widehat\Gamma_{j,n},
 \qquad \|P_{j,n}-P^\star\|_1=O(n^{-1/2}),
 \label{eq:Pjn-star}
\end{equation}
and
\begin{equation}
 I(P_{j,n},\mathcal N)
 =C(\Gamma)+\lambda(\widehat\Gamma_{j,n}-\Gamma)+O(n^{-1}).
 \label{eq:C-local-expansion}
\end{equation}
We then apply Lemma~\ref{lem:type-approx} with $P=P_{j,n}$ and $N=N_n$.
This gives an $N_n$-type $t_{j,n}$ satisfying
\begin{align}
 \E_{t_{j,n}}[c(X)]&\le\widehat\Gamma_{j,n},
 \label{eq:tjn-cost}\\
 \|t_{j,n}-P_{j,n}\|_1&\le\frac{2(|\cX|-1)}{N_n},
 \label{eq:tjn-distance}
\end{align}
and hence, from \eqref{eq:Pjn-star} and \eqref{eq:C-local-expansion},
\begin{align}
 \|t_{j,n}-P^\star\|_1&=O(n^{-1/2}),
 \label{eq:tjn-Pstar}\\
 I(t_{j,n},\mathcal N)
 &=C(\Gamma)+\lambda(\widehat\Gamma_{j,n}-\Gamma)
      +O\!\left(\frac{\log n}{n}\right),
 \label{eq:tjn-I}\\
 V(t_{j,n},\mathcal N)&=\cqV(\Gamma)+O(n^{-1/2}).
 \label{eq:tjn-V}
\end{align}
The last line follows from Lemma~\ref{lem:V-continuity}.
Every class-$j$ payload codeword will have type $t_{j,n}$ and
per-symbol cost at most $\widehat\Gamma_{j,n}$.

Multiplying \eqref{eq:tjn-I} by $N_n$ and using
\eqref{eq:payload-gamma-expansion}, we obtain
\begin{equation}
 N_nI(t_{j,n},\mathcal N)
 =nC(\Gamma)+\sqrt n\,\lambda u_j+O(\log n).
 \label{eq:NI-shell-expansion}
\end{equation}
Also, by \eqref{eq:tjn-V} and $\ell_n=O(\log n)$,
\begin{equation}
 \sqrt{N_nV(t_{j,n},\mathcal N)}= \sqrt{n\cqV(\Gamma)} +O(1).
 \label{eq:quantitative-payload-dispersion}
\end{equation}
All these bounds are uniform over the two classes.

\subsection{Step 5: choose message-class sizes and construct the payload codes}

For a fixed constant $A>0$, to be chosen sufficiently large, let
\begin{equation}
 \widetilde M_n
 \coloneqq\left\lfloor\exp\bigl(nC(\Gamma)+\sqrt n\,r
                                  -A\log n\bigr)\right\rfloor.
 \label{eq:Mn-target}
\end{equation}
Choose the two class sizes by
\begin{equation}
 M_{1,n}=\lfloor p_1\widetilde M_n\rfloor,
 \qquad M_{2,n}=\widetilde M_n-M_{1,n}.
 \label{eq:group-sizes}
\end{equation}
Thus $M_{j,n}=p_j\widetilde M_n+O(1)$ for $j\in\{1,2\}$,
and both class sizes are positive for sufficiently large $n$. Define
\begin{equation}
 q_{j,n}\coloneqq\frac{M_{j,n}}{\widetilde M_n}
 =p_j+O(\widetilde M_n^{-1}).
 \label{eq:message-class-probabilities}
\end{equation}
Since $C(\Gamma)>0$, $\widetilde M_n$ grows exponentially, and
these differences are exponentially small. For each class,
\begin{equation}
 \log M_{j,n}
 =nC(\Gamma)+\sqrt n\,r-A\log n+\log p_j+o(1).
 \label{eq:log-Mjn}
\end{equation}

We set the payload error targets to
\begin{equation}
 \varepsilon_{j,n}\coloneqq\PhiG(\pi_j)-n^{-1/2}.
 \label{eq:shell-error}
\end{equation}
For all sufficiently large $n$, these targets stay in a fixed compact
subinterval $J$ of $(0,1)$, and
$\PhiG^{-1}(\varepsilon_{j,n})=\pi_j+O(n^{-1/2})$.
Proposition~\ref{prop:cc-achievability}, specifically
\eqref{eq:cc-quantitative}, gives a type-$t_{j,n}$
payload code of length $N_n$ and error at most
$\varepsilon_{j,n}$, with logarithmic size at least
\begin{align}
 &N_nI(t_{j,n},\mathcal N)
   +\sqrt{N_nV(t_{j,n},\mathcal N)}\,
         \PhiG^{-1}(\varepsilon_{j,n})-K_J\log N_n
         \notag\\
 &\qquad\stackrel{\text{(a)}}{=}
   nC(\Gamma)+\sqrt n\,\lambda u_j
   +\sqrt{N_nV(t_{j,n},\mathcal N)}\,
         \PhiG^{-1}(\varepsilon_{j,n})
   +O(\log n)
   \notag\\
 &\qquad\stackrel{\text{(b)}}{=}
   nC(\Gamma)+\sqrt n\,\lambda u_j
   +\sqrt{n\cqV(\Gamma)}\,
         \PhiG^{-1}(\varepsilon_{j,n})
   +O(\log n)
   \notag\\
 &\qquad\stackrel{\text{(c)}}{=}
   nC(\Gamma)+\sqrt n
   \left(\lambda u_j+\pi_j\sqrt{\cqV(\Gamma)}\right)
   +O(\log n)
   \notag\\
 &\qquad\stackrel{\text{(d)}}{=}
   nC(\Gamma)+\sqrt n\,r+O(\log n).
 \label{eq:shell-normalized-rate}
\end{align}
Here, equality~(a) above uses \eqref{eq:NI-shell-expansion}.
Equality~(b) uses \eqref{eq:quantitative-payload-dispersion}
and the boundedness of $\PhiG^{-1}(\varepsilon_{j,n})$,
since the error targets lie in a fixed compact interval
$J\subset(0,1)$.
Equality~(c) uses \eqref{eq:shell-error}, which gives
$\PhiG^{-1}(\varepsilon_{j,n})=\pi_j+O(n^{-1/2})$. Finally, equality~(d) uses \eqref{eq:quantitative-cost-deviations}.
Choosing $A$ sufficiently large in \eqref{eq:Mn-target} therefore
ensures that the above payload code from Proposition \ref{prop:cc-achievability} has at least $M_{j,n}$
messages, i.e., the bound in \eqref{eq:shell-normalized-rate} is at least $\log M_{j,n}$, where the class sizes $M_{j,n}$ are defined in \eqref{eq:group-sizes}. If necessary, retain the $M_{j,n}$ messages with smallest
conditional error and add the discarded POVM elements to one of the
retained decoder elements. The resulting code has exactly $M_{j,n}$
messages and average error at most $\varepsilon_{j,n}$.
All retained codewords have the same type, so this operation does
not change the class cost.

\subsection{Step 6: concatenate the class-label header and payload}

To transmit a message $m$, the encoder sends the header codeword
identifying the message class $j$, followed by the payload codeword
assigned to $m$ in the class-$j$ subcode. The receiver measures the
header output to obtain an estimate $\hat j$, then applies the
class-$\hat j$ payload POVM to the remaining $N_n$ output systems.
If the header is decoded incorrectly, we count an error.
The average error within a class is at most
$\delta_n+\varepsilon_{j,n}$, where $\delta_n \leq n^{-2}$ from Lemma~\ref{lem:header}. The full average error therefore satisfies
\begin{align}
 \bar P_{\mathrm e}^{(n)}
 &\le\delta_n+\sum_{j=1}^2q_{j,n}\varepsilon_{j,n}\notag\\
 &\le n^{-2}
       +\mathcal K\!\left(\frac{r}{\sqrt{\cqV(\Gamma)}},\kappa_V\right)
       -n^{-1/2}+O(\widetilde M_n^{-1})\notag\\
 &\le\mathcal K\!\left(\frac{r}{\sqrt{\cqV(\Gamma)}},\kappa_V\right)
 \label{eq:full-error}
\end{align}
for all sufficiently large $n$, where the second inequality above follows by applying
\eqref{eq:message-class-probabilities}, \eqref{eq:shell-error} and \eqref{eq:Pi-objective}, in that order. 

\subsection{Step 7: verify the exact mean and variance constraints}

Let $S_{j,n}$ be the deterministic total cost of each class-$j$
codeword. Then
\begin{align}
 S_{j,n}
 &=h_{j,n}+N_n\E_{t_{j,n}}[c(X)]\notag\\
 &\le h_{j,n}+N_n\widehat\Gamma_{j,n}
 =n\gamma_{j,n}.
 \label{eq:actual-shell-cost-upper}
\end{align}
Moreover, boundedness of $c$ gives
\[
 N_n\left|\E_{t_{j,n}}[c(X)]-\widehat\Gamma_{j,n}\right|
 \le N_nc_{\max}\|t_{j,n}-P_{j,n}\|_1\le B.
\]
Thus
\begin{equation}
 S_{j,n}=n\gamma_{j,n}+d_{j,n},
 \qquad -B\le d_{j,n}\le0.
 \label{eq:actual-shell-cost-close}
\end{equation}
Since $\pi_1<\pi_2$, we have $u_1>u_2$. The target total costs
differ by $\sqrt n\,\theta_n(u_1-u_2)$, so the bounded corrections
in \eqref{eq:actual-shell-cost-close} imply $S_{1,n}>S_{2,n}$ for
all sufficiently large $n$. Hence the constructed code has exactly
two distinct total-cost levels.

Let $M_0$ be the uniformly distributed message and let $L_n$ denote
its class label, so that $\Prb\{L_n=j\}=q_{j,n}$. If $X^n$ is
the transmitted codeword, its random total cost is
\[
 S_n\coloneqq\sum_{i=1}^n c(X_i)=S_{L_n,n}.
\]
Here $L_n$ has the actual class probabilities $q_{j,n}$, whereas
$L$ has the ideal probabilities $p_j$.

By \eqref{eq:message-class-probabilities} and
$0\le S_{j,n}\le nc_{\max}$, replacing $q_{j,n}$ by $p_j$
changes the mean by $O(n/\widetilde M_n)$ and the variance by
$O(n^2/\widetilde M_n)$, both of which are $o(1)$.
Therefore, \eqref{eq:gamma-mean-slack} and
\eqref{eq:actual-shell-cost-upper} imply
\begin{align}
 \E[S_n]
 &\le n\sum_{j=1}^2p_j\gamma_{j,n}+O(n/\widetilde M_n)\notag\\
 &=n\Gamma-1+O(n/\widetilde M_n)\notag\\
 &\le n\Gamma
 \label{eq:mean-cost-final-ach}
\end{align}
for all sufficiently large $n$.

For the variance under the ideal class probabilities, the triangle
inequality in $L^2$ after centering gives
\begin{align}
 \sqrt{\Var(S_{L,n})}
 &\le\sqrt{\Var(n\gamma_{L,n})}+\sqrt{\Var(d_{L,n})}\notag\\
 &\le\sqrt n\,\theta_n\sqrt V+B\notag\\
 &=\sqrt{nV}-(b\sqrt V-B).
 \label{eq:quantitative-variance-slack}
\end{align}
Here \eqref{eq:gamma-var-slack} gives the first variance term, and
$|d_{j,n}|\le B$ bounds the second.
Since $b\sqrt V-B>0$, and the change to the actual class
probabilities contributes only $O(n^2/\widetilde M_n)$,
\begin{equation}
 \Var(S_n)
 \le\bigl(\sqrt{nV}-(b\sqrt V-B)\bigr)^2
       +O(n^2/\widetilde M_n)
 \le nV
 \label{eq:total-var-final-ach}
\end{equation}
for all sufficiently large $n$.
Since $\costbar(X^n)=S_n/n$, the concatenated code satisfies
both cost constraints for all sufficiently large $n$.

\subsection{Step 8: derive rate achievability and the error formulation}

For rate achievability, fix $\epsilon\in(0,1)$ and specialize the
construction to
\[
 r=r_\epsilon\coloneqq r^*(\epsilon,\Gamma,V).
\]
By continuity and strict monotonicity in
Proposition~\ref{prop:K-properties},
$\mathcal K(r_\epsilon/\sqrt{\cqV(\Gamma)},\kappa_V)=\epsilon$.
Steps~1--7 now give a feasible code of size $\widetilde M_n$ and average
error at most $\epsilon$ for all sufficiently large $n$.
Consequently,
\begin{equation}
 \log M^*(n,\epsilon,\Gamma,V)
 \ge nC(\Gamma)+\sqrt n\,r^*(\epsilon,\Gamma,V)-O(\log n).
 \label{eq:quantitative-rate-achievability}
\end{equation}
This proves the achievability part of \eqref{eq:rate-expansion-main}.  

For the error formulation, return to an arbitrary fixed $r\in\mathbb R$
and retain the construction of Steps~1--4.
In \eqref{eq:group-sizes}--\eqref{eq:message-class-probabilities},
replace $\widetilde M_n$ by the prescribed $M_n(r)$.
Choose a compact interval $J\subset(0,1)$ whose interior contains
both $\PhiG(\pi_j)$, and use the constant $K_J$ from
Proposition~\ref{prop:cc-achievability}. Replace the payload error targets by
\[
 \varepsilon_{j,n}\coloneqq
 \PhiG\!\left(
 \frac{\log M_{j,n}-N_nI(t_{j,n},\mathcal N)+K_J\log N_n}
      {\sqrt{N_nV(t_{j,n},\mathcal N)}}\right).
\]
By \eqref{eq:quantitative-cost-deviations},
\eqref{eq:NI-shell-expansion}, and
\eqref{eq:quantitative-payload-dispersion}, the argument of $\PhiG$
is $\pi_j+O(\log n/\sqrt n)$. Thus $\varepsilon_{j,n}\in J$ eventually,
and \eqref{eq:cc-quantitative} supplies at least $M_{j,n}$ messages
per class. Trim within each class as in Step~5. Step~7 remains valid
with $M_n(r)$ in place of $\widetilde M_n$. The Lipschitz continuity of $\PhiG$,
\eqref{eq:Pi-objective}, and the first inequality in
\eqref{eq:full-error} give
\begin{equation}
 \bar P_{\mathrm e}^*(n,M_n(r),\Gamma,V)
 \le\mathcal K\!\left(
       \frac{r}{\sqrt{\cqV(\Gamma)}},\kappa_V\right)
       +O\!\left(\frac{\log n}{\sqrt n}\right).
 \label{eq:ach-error-final}
\end{equation}
Together with \eqref{eq:converse-error-final}, this proves
\eqref{eq:error-form-main} and completes the proof of
Theorem~\ref{thm:main}.

\appendices

\section{\label{proofs_appendix}}

\subsection{Proof of Proposition \ref{prop:golden}\label{prop:golden_proof}}

We first establish the following directional-derivative identity, which will be used in the proof.

\begin{lemma}[Directional derivative of Holevo information]
\label{lem:directional-I}
Let $P$ and $Q$ be distributions and set $P_\theta=(1-\theta)P+\theta Q$.  Then the right directional derivative exists as an extended real number and
\begin{equation}
  \left.\frac{\dd}{\dd\theta}I(P_\theta,\mathcal{N})\right|_{\theta=0^+}
  =\sum_x(Q(x)-P(x))D(\rho_B^x\|\rho_B^P).
  \label{eq:directional-I}
\end{equation}
In particular, if $\supp(\rho_B^Q) \nsubseteq \supp(\rho_B^P)$, then the derivative is $+\infty$. Furthermore, for $Q=\delta_x$,
\begin{equation}
  \left.\frac{\dd}{\dd\theta}
  I((1-\theta)P+\theta\delta_x,\mathcal{N})
  \right|_{\theta=0^+}
  =D(\rho_B^x\|\rho_B^P)-I(P,\mathcal{N}).
  \label{eq:directional-delta}
\end{equation}
\end{lemma}

\begin{proof}[Proof of Lemma \ref{lem:directional-I}]
We obtain (\ref{eq:directional-I})
by dividing Holevo and Shirokov~\cite[Eq. (7)]{HolevoShirokov2004} by $\eta$ and letting $\eta \rightarrow 0$. The remaining conclusions then follow.
\end{proof}

We now prove Proposition \ref{prop:golden}. First, suppose an optimizer $P^\star$ had cost strictly below $\Gamma$.  Because $\Gamma<\Gamma^*$, there exists a distribution $Q$ with $I(Q,\mathcal{N})>C(\Gamma)$ and necessarily $\E_Q[c(X)]>\Gamma$.  For sufficiently small $\theta>0$, the mixture $(1-\theta)P^\star+\theta Q$ still has cost at most $\Gamma$, while concavity of $I$ gives
\begin{equation}
  I((1-\theta)P^\star+\theta Q,\mathcal{N})
  \ge(1-\theta)C(\Gamma)+\theta I(Q,\mathcal{N})
  >C(\Gamma),
\end{equation}
contradicting optimality.  Hence $\E_{P^\star}[c(X)]=\Gamma$.

Because $C(\Gamma)$ is differentiable at $\Gamma$ by assumption \ref{ass3b}, $\lambda=C'(\Gamma)$ is the unique supporting slope.  Concavity gives, for every cost value $g \geq \Gamma_0$,
\begin{equation}
  C(g)\le C(\Gamma)+\lambda(g-\Gamma).
  \label{eq:supporting-C}
\end{equation}

We now prove that $C(\cdot)$ is strictly increasing on
$(\Gamma_0,\Gamma^\ast)$. Suppose, by contradiction, that
\[
\Gamma_0<g_1<g_2<\Gamma^\ast
\]
and $C(g_1)=C(g_2)$. Since $C(\cdot)$ is nondecreasing and concave,
the secant slope between $g_1$ and $g_2$ is zero, and concavity implies
that every secant slope to the right of $g_2$ is at most zero.
Monotonicity implies that these slopes are also nonnegative. Hence
$C(g)=C(g_2)$ for every $g\geq g_2$. In particular,
\[
C(g_2)=C(\Gamma^\ast)=C_{\max},
\]
contradicting the definition of $\Gamma^\ast$. Thus $C(\cdot)$ is
strictly increasing on $(\Gamma_0,\Gamma^\ast)$.

Since $\Gamma<\Gamma^\ast$, choose any
$g\in(\Gamma,\Gamma^\ast)$. Then strict monotonicity and \eqref{eq:supporting-C} give
\[
0<C(g)-C(\Gamma)
\leq
\lambda(g-\Gamma).
\]
Since $g-\Gamma>0$, it follows that $\lambda = C'(\Gamma) > 0$.

Next, recalling \eqref{eq:supporting-C} again, we have that for every input distribution $P$,
\begin{equation}
  I(P,\mathcal{N})-\lambda(\E_P[c(X)]-\Gamma)
  \le C(\Gamma).
  \label{eq:lagrangian-global}
\end{equation}
Indeed, if $g=\E_P[c(X)]$, then $I(P,\mathcal{N})\le C(g)$, and \eqref{eq:supporting-C} applies.  At $P=P^\star$, equality holds because $I(P^\star,\mathcal{N})=C(\Gamma)$ and $\E_{P^\star}[c(X)]=\Gamma$.

Fix $x$ and define $P_\theta=(1-\theta)P^\star+\theta\delta_x$. Since $P^\star$ maximizes the LHS of \eqref{eq:lagrangian-global}, the right directional derivative at $\theta=0$ of 
\begin{equation}
    \theta \mapsto I(P_\theta, \mathcal{N}) - \lambda \left( \mathbb{E}_{P_\theta}[c(X)] - \Gamma \right)
\end{equation}
is nonpositive.  Lemma~\ref{lem:directional-I} gives
\begin{align}
0
&\ge
D(\rho_B^x\|\rho_B^\star)-C(\Gamma)
-\lambda(c(x)-\Gamma),
\end{align}
which is \eqref{eq:golden-ineq}.  The right-hand side of \eqref{eq:golden-ineq} is finite.  Hence $D(\rho_B^x\|\rho_B^\star)<\infty$, which is equivalent to
\begin{equation}
  \supp(\rho_B^x)\subseteq\supp(\rho_B^\star).
\end{equation}

Finally multiply \eqref{eq:golden-ineq} by $P^\star(x)$ and sum over $x$.  The left side sums to $C(\Gamma)$, while the right side sums to
\begin{equation}
  C(\Gamma)+\lambda(\E_{P^\star}[c(X)]-\Gamma)=C(\Gamma).
\end{equation}
Thus the weighted sum of the nonpositive gaps in \eqref{eq:golden-ineq} is zero.  Every gap with $P^\star(x)>0$ must therefore vanish, proving \eqref{eq:golden-eq}.

\subsection{Proof of Lemma \ref{lem:stability}}

Assume, for the sake of contradiction, that there are sequences $\eta_k\downarrow0$ and $P_k$ such that
\begin{equation}
  \E_{P_k}[c(X)]\le\Gamma+\eta_k,
  \qquad
  \norm{P_k-P^\star}_1\ge \beta,
  \qquad
  I(P_k,\mathcal{N})>C(\Gamma)-\frac1k.
\end{equation}
The simplex is compact, so a subsequence converges to some $\bar P$. By continuity of the cost and Holevo information,
\begin{equation}
  \E_{\bar P}[c(X)]\le\Gamma,
  \qquad
  I(\bar P,\mathcal{N})\ge C(\Gamma),
  \qquad
  \norm{\bar P-P^\star}_1\ge\beta.
\end{equation}
Thus, $\bar P$ is a second capacity-achieving distribution at cost $\Gamma$, contradicting uniqueness of $P^\star$.

\subsection{Proof of Lemma \ref{lem:V-continuity}}

Let $\mathcal K\coloneqq \supp(\rho_B^\star)$. By Proposition~\ref{prop:golden},
$\supp(\rho_B^x)\subseteq\mathcal K$ for every $x$.
Consequently, each $\rho_B^x$ maps $\mathcal K$ into itself and
is zero on $\mathcal K^\perp$. Define the operator
$A_x:\mathcal K\to\mathcal K$ by $A_xv\coloneqq \rho_B^xv$ for
$v\in\mathcal K$. For a distribution $P$, let
$A_P\coloneqq \sum_xP(x)A_x$, and write $A_\star\coloneqq A_{P^\star}$.
Thus $A_P$ is the restriction of $\rho_B^P$ to $\mathcal K$.
Each of these restricted operators is positive semidefinite and
has trace one on $\mathcal K$.

Since $\mathcal K$ is the support of $\rho_B^\star$, all eigenvalues
of $A_\star$ are strictly positive. Let
$\mu_\star\coloneqq \lambda_{\min}(A_\star)>0$ be its smallest eigenvalue,
and define the neighborhood
$\mathcal U\coloneqq \{P\in\mathcal P(\cX):
\|P-P^\star\|_1<\mu_\star/2\}$.
For every $P\in\mathcal U$,
\begin{align}
\|A_P-A_\star\|_\infty
&\le \sum_x |P(x)-P^\star(x)|\,\|A_x\|_\infty \label{normi1}\\
&\le \|P-P^\star\|_1
<\frac{\mu_\star}{2}, \label{normi2}
\end{align}
where $\|A_x\|_\infty\le1$ because $A_x$ is positive semidefinite
with trace one. Therefore, for every $v\in\mathcal K$,
\begin{align}
\langle v,A_Pv\rangle
&\ge \langle v,A_\star v\rangle
     -\|A_P-A_\star\|_\infty\|v\|^2\\
&\ge \mu_\star\|v\|^2
     -\|A_P-A_\star\|_\infty\|v\|^2\\
&\ge \frac{\mu_\star}{2}\|v\|^2. \label{hgri}
\end{align}
In particular, $A_P$ is positive definite with eigenvalues in
$[\mu_\star/2,1]$ throughout $\mathcal U$.
For any $P,Q\in\mathcal U$, the resolvent representation of the
logarithm gives (cf.~\cite[Ex.~1(ii)]{Ghazanfari:2020})
\begin{equation}
 \|\log A_P-\log A_Q\|_\infty
 \le \frac{2}{\mu_\star}\|A_P-A_Q\|_\infty
 \le \frac{2}{\mu_\star}\|P-Q\|_1,
 \label{eq:local-log-lipschitz}
\end{equation}
where the second inequality follows as in
\eqref{normi1}--\eqref{normi2}.
Hence $P\mapsto\log A_P$ is Lipschitz continuous on $\mathcal U$.
It is also uniformly bounded there, since the eigenvalues of
$A_P$ lie in $[\mu_\star/2,1]$.

For each fixed $x$, let $L_x$ be the operator on $\mathcal K$
that equals $\log A_x$ on $\supp(A_x)$ and equals zero on
$\ker(A_x)$. This specifies the logarithm even when $A_x$ has
zero eigenvalues. Both original states $\rho_B^x$ and $\rho_B^P$
are zero on $\mathcal K^\perp$, and their logarithms on their
supports agree with those of their restrictions. Consequently,
the defining trace formula \eqref{eq:rel-var} becomes
\begin{align}
V(\rho_B^x\|\rho_B^P)
&=\operatorname{Tr}_{\mathcal K}
  \bigl[A_x(L_x-\log A_P)^2\bigr]\\
&\quad-
  \left(
  \operatorname{Tr}_{\mathcal K}
  \bigl[A_x(L_x-\log A_P)\bigr]
  \right)^2.
\end{align}
Here $\operatorname{Tr}_{\mathcal K}$ denotes the trace of an
operator acting on $\mathcal K$. Since $A_x$ and $L_x$ are fixed,
the right-hand side is a polynomial of degree at most two in
the entries of $\log A_P$, with fixed coefficients.
The boundedness and Lipschitz continuity of $\log A_P$ therefore
show that $P\mapsto V(\rho_B^x\|\rho_B^P)$ is bounded and
Lipschitz continuous on $\mathcal U$.

Finally,
$V(P,\mathcal N)=\sum_xP(x)V(\rho_B^x\|\rho_B^P)$
is a finite sum of products of bounded Lipschitz functions,
so there exists $L_V<\infty$ such that
\begin{equation}
 |V(P,\mathcal N)-V(Q,\mathcal N)|
 \le L_V\|P-Q\|_1,
 \qquad P,Q\in\mathcal U.
 \label{eq:local-variance-lipschitz}
\end{equation}
Since $V(P^\star,\mathcal N)=\cqV(\Gamma)>0$, we may shrink
$\mathcal U$ so that
$V(P,\mathcal N)\ge\cqV(\Gamma)/2$ throughout $\mathcal U$.
For $P,Q\in\mathcal U$, this gives
\begin{equation}
 \left|\sqrt{V(P,\mathcal N)}-\sqrt{V(Q,\mathcal N)}\right|
 \le
 \frac{|V(P,\mathcal N)-V(Q,\mathcal N)|}
      {\sqrt{2\cqV(\Gamma)}},   
\end{equation}
which proves that $P\mapsto\sqrt{V(P,\mathcal N)}$ is also
Lipschitz continuous on $\mathcal U$.
In particular, $P_n\to P^\star$ implies
$V(P_n,\mathcal N)\to V(P^\star,\mathcal N)=\cqV(\Gamma)$.

\subsection{Proof of Proposition \ref{prop:K-properties}}
\label{app:K-properties}

\emph{Existence and regularity.}
The inequality constraint $\E[Z]\ge a$ in
\eqref{eq:K-def} can be replaced by $\E[Z]=a$ without changing
the infimum. This is precisely the equality-mean formulation
in \cite[(12)]{Gaussian_mean_var}.
By \cite[Lemma~3]{Gaussian_mean_var}, the equality-mean problem
has a minimizer with at most three support points, which is also
a minimizer of \eqref{eq:K-def} because the infima agree.
Conversely, the strict inequality above shows that every
minimizer of \eqref{eq:K-def} must have mean $a$, and hence
also minimizes the equality-mean problem. Thus the two problems
have the same minimizers. Strict increase in $a$ and strict decrease
in $v$ follow from
\cite[Lemma~3]{Gaussian_mean_var}.
This proves the existence assertion in \ref{krv1}, property
\ref{krv5}, and the strict monotonicity in \ref{krv4}.

We now prove the Lipschitz bound in property~\ref{krv3} by varying
the two arguments $a$ and $v$ separately. For the first argument, we fix
$h\ge0$ and choose an optimizer $Z$ for $\mathcal K(a,v)$.
The random variable $Z+h$ is feasible for $\mathcal K(a+h,v)$.
Since $\PhiG'=\phiG\le1/\sqrt{2\pi}$, monotonicity in $a$ gives
\begin{equation}
 0\le\mathcal K(a+h,v)-\mathcal K(a,v)
 \le\E[\PhiG(Z+h)-\PhiG(Z)]
 \le\frac{h}{\sqrt{2\pi}}.
 \label{eq:K-mean-Lipschitz-proof}
\end{equation}
For the second argument, we fix $v>w\ge0$ and choose an optimizer
$Z$ for $\mathcal K(a,v)$. As established above, $\E[Z]=a$, while
$\Var(Z)= v$. Since
$\sup_z|\PhiG''(z)|=\sup_z|z|\phiG(z)=1/\sqrt{2\pi e}$,
Taylor's theorem gives
\[
 \PhiG(z)\ge\PhiG(a)+\phiG(a)(z-a)
                  -\frac{(z-a)^2}{2\sqrt{2\pi e}},
 \qquad z\in\mathbb R.
\]
Taking expectations at $z=Z$ eliminates the linear term because
$\E[Z-a]=0$. Since the point mass at $a$ is also feasible, we obtain
\begin{equation}
 0\le\PhiG(a)-\mathcal K(a,v)
 \le\frac{\Var(Z)}{2\sqrt{2\pi e}}
 =\frac{v}{2\sqrt{2\pi e}}.
 \label{eq:K-variance-Taylor-bound}
\end{equation}
We next mix the law of $Z$ with a point mass at $a$, assigning
weights $w/v$ and $1-w/v$, respectively. Both components have mean
$a$, so the mixture has mean $a$ and variance
$(w/v)\Var(Z)\le w$. It is therefore feasible for
$\mathcal K(a,w)$, and the expected value of \(\Phi\) under this mixture is
$(w/v)\mathcal K(a,v)+(1-w/v)\PhiG(a)$. Consequently,
\begin{align}
 0\le\mathcal K(a,w)-\mathcal K(a,v)
 &\le\left(1-\frac wv\right)
       \bigl[\PhiG(a)-\mathcal K(a,v)\bigr]\notag\\
 &\le\frac{v-w}{2\sqrt{2\pi e}},
 \label{eq:K-variance-Lipschitz-proof}
\end{align}
where the first inequality uses monotonicity in $v$ and the last
uses \eqref{eq:K-variance-Taylor-bound}. This argument includes
$w=0$; the case $v=w$ is immediate. Interchanging the two means or
the two variance budgets when necessary gives absolute-value bounds
in each argument. The triangle inequality
\[
 |\mathcal K(a,v)-\mathcal K(b,w)|
 \le |\mathcal K(a,v)-\mathcal K(b,v)|
    +|\mathcal K(b,v)-\mathcal K(b,w)|
\]
then proves \eqref{eq:K-joint-Lipschitz}, and hence property~\ref{krv3}.

To obtain \eqref{-9lkk}, fix a compact interval
$J=[\alpha,\beta]\subset\mathbb R$ and finite $v\ge0$.
For $a<b$ in $J$, let $Z_b$ be an optimizer for
$\mathcal K(b,v)$. As shown above,
$\E[Z_b]=b$ and $\Var(Z_b)= v$. Choose
$T>\max\{|\alpha|,|\beta|\}+\sqrt{2v}$.
Chebyshev's inequality gives
$\Prb\{|Z_b|\le T\}\ge1/2$, uniformly for $b\in J$.
Since $Z_b-(b-a)$ is feasible for $\mathcal K(a,v)$ and
$b-a\le\beta-\alpha$,
\begin{align}
\mathcal K(b,v)-\mathcal K(a,v)
&\ge \E[\PhiG(Z_b)-\PhiG(Z_b-(b-a))]\notag\\
&\ge \tfrac12(b-a)\,\phiG(T+\beta-\alpha)
\eqqcolon m_{J,v}(b-a).
\label{eq:K-local-lower-slope}
\end{align}
This proves \eqref{-9lkk} with $m_{J,v}>0$ independent of
$a,b\in J$.

To prove property \ref{krv6}, note that for fixed $v \geq 0$, $\mathcal{K}(a,v)$ is strictly increasing in $a$ and takes values in $(0,1)$. Hence, the limits as $a\to-\infty$ and $a\to+\infty$ exist and belong to $[0,1]$. Moreover, \cite[Lemma 3]{Gaussian_mean_var} states that for every $\epsilon\in(0,1)$, there exists a unique $a_\epsilon\in\mathbb{R}$ such that $\mathcal{K}(a_\epsilon,v)=\epsilon$. Therefore, the lower limit cannot be strictly positive, since one may choose $\epsilon$ smaller than it, and the upper limit cannot be strictly less than one, since one may choose $\epsilon$ larger than it. Thus, the two limits are $0$ and $1$, respectively.
If $v=0$, every feasible variable is constant, and strict increase
of $\PhiG$ gives the unique optimizer $Z=a$.

It now remains to prove uniqueness and the two-support-point property for all fixed $v > 0$. Let $t_0=a^2+v$ and define, on the convex set
$D \coloneqq \{(m,t)\in\R^2:t \geq m^2\}$,
\begin{equation}
  F(m,t)\coloneqq
  \min \{\E[\PhiG(X)]:\E[X]=m,\ \E[X^2] =  t\}.
  \label{eq:K-moment-value}
\end{equation}
Note that $F(a, t_0) = \mathcal{K}(a, v)$. The function $F$ is convex and is finite. The supporting-plane theorem for finite convex functions
\cite[Theorem~23.4]{Rockafellar1970} therefore gives real $b,c$ such
that, with $F_0 \coloneqq F(a,t_0)$,
\begin{equation}
  F(m,t)\ge F_0+b(m-a)+c(t-t_0),
  \qquad t \geq m^2.
  \label{eq:K-supporting-plane}
\end{equation}
Applying \eqref{eq:K-supporting-plane} with $m=x$ and $t=x^2$ yields
\begin{equation}
  \Phi(x) = F(x, x^2) \geq F_0+b(x-a)+c(x^2-t_0) \eqqcolon q(x)
  \label{eq:K-quadratic-minorant}
\end{equation}
for all $x\in\R$. Now consider any minimizer $Z$ in $F(a, t_0) = \mathcal{K}(a, v)$. From properties \ref{krv4} and \ref{krv5}, we have $\mathbb{E}[Z] = a$ and
$\E[Z^2] = t_0$. In particular, $\operatorname{Var}(Z) = v > 0$. Hence,
\begin{equation}
  F_0=\E[\PhiG(Z)]
  \ge \E[q(Z)]
  =F_0,
  \label{eq:K-contact-equality}
\end{equation}
where the inequality above follows from \eqref{eq:K-quadratic-minorant}. Combining \eqref{eq:K-quadratic-minorant} and \eqref{eq:K-contact-equality} gives us $\PhiG(Z)=q(Z)$ almost surely.
Thus every optimizer $Z$ is
supported on the same contact set
$\mathcal C=\{x\in\R:\PhiG(x)=q(x)\}$.

\emph{Two contact points and uniqueness.}
Define $h(x)=\PhiG(x)-q(x)$. Then $h(x) \geq 0$ for all $x \in \mathbb{R}$ and $h(x)= 0$ for all $x \in \mathcal{C}$. Since $h$ is differentiable, we have $h(x) = h'(x) = 0$ for all $x \in \mathcal{C}$. Suppose $|\mathcal{C}| \geq 3$. By Rolle's theorem, three or more distinct contacts would therefore give
at least five distinct zeros of $h'$.
Applying Rolle's theorem twice more would give at least four
distinct zeros of $h''$ and at least three of $h'''$. But
\begin{equation}
  h'''(x)=\PhiG'''(x)=(x^2-1)\phiG(x)
  \label{eq:K-third-derivative}
\end{equation}
vanishes only at $-1$ and $1$. Thus $\mathcal C$ has at most two
points. But every minimizer $Z$ has positive variance,
so $\mathcal C$ has exactly two points, say $x_-<x_+$. In particular $x_-<a<x_+$.

Every optimizer is supported on $\{x_-,x_+\}$ and has mean $a$.
Its probabilities must therefore be
\[
  \Prb\{Z=x_-\}=\frac{x_+-a}{x_+-x_-},
  \qquad
  \Prb\{Z=x_+\}=\frac{a-x_-}{x_+-x_-}.
\]
These probabilities are uniquely determined and are both positive.
Every optimizer consequently has the same law. This proves the uniqueness assertion in
\ref{krv1} and property \ref{krv2}.

\emph{One-dimensional formula.}
Let $x_-=a-d$, where $d>0$. A two-point law of mean $a$ has
variance $(a-x_-)(x_+-a)$, so variance $v$ forces
$x_+=a+v/d$. The mean then gives the probabilities in
\eqref{eq:K-optimizer}. Conversely, every $d>0$ in that formula
defines a feasible law with mean $a$ and variance $v$, proving
\eqref{eq:K-two-point}. Attainment and uniqueness of the optimizing
law imply attainment and uniqueness of the minimizing $d$.

\subsection{Proof of Proposition \ref{prop:uniform-qht}}

\emph{The restricted subspace.} Let $\mathcal K\coloneqq \supp(\rho_B^\star)$ and $d\coloneqq \dim\mathcal K$. By Proposition~\ref{prop:golden}, $\supp(\rho_B^x)\subseteq\mathcal K$ for every $x\in\cX$. We therefore replace each $\rho_B^x$, originally regarded as an operator on $\mathcal H_B$, by its restriction $\rho_B^x|_{\mathcal K}$, regarded as an operator on the smaller Hilbert space $\mathcal K$. We retain the notation $\rho_B^x$ for this restricted operator. Likewise, for every distribution $t$, we regard $\rho_B^t$ as an operator on $\mathcal K$. This restriction does not change the hypothesis-testing divergence $D_h^\epsilon(\rho_B^{x^n}\|(\rho_B^t)^{\otimes n})$. Indeed, both $\rho_B^{x^n}$ and $(\rho_B^t)^{\otimes n}$ are supported on $\mathcal K^{\otimes n}$. Hence, for any binary test $Q$ acting on $\mathcal H_B^{\otimes n}$, only the action of $Q$ on the subspace $\mathcal K^{\otimes n}$ contributes to either $\Tr[Q\rho_B^{x^n}]$ or $\Tr[Q(\rho_B^t)^{\otimes n}]$. Let $Q_{\mathcal K}$ denote the restriction of $Q$ to $\mathcal K^{\otimes n}$. Then
\begin{align*}
\Tr[Q\rho_B^{x^n}]
&=\Tr[Q_{\mathcal K}\rho_B^{x^n}],\\
\Tr[Q(\rho_B^t)^{\otimes n}]
&=\Tr[Q_{\mathcal K}(\rho_B^t)^{\otimes n}].
\end{align*}
Conversely, any binary test $Q_{\mathcal K}$ on $\mathcal K^{\otimes n}$ can be regarded as a binary test on $\mathcal H_B^{\otimes n}$ by defining it to act as zero on the orthogonal complement of $\mathcal K^{\otimes n}$. Therefore $D_h^\epsilon(\rho_B^{x^n}\|(\rho_B^t)^{\otimes n})$ has the same value whether the hypothesis-testing problem is formulated on $\mathcal H_B^{\otimes n}$ or on the smaller space $\mathcal K^{\otimes n}$.

\emph{Neighborhood argument.}
Let $\mu_\star\coloneqq \lambda_{\min}(\rho_B^\star|_{\mathcal K})>0$.
The norm estimate \eqref{normi1}--\eqref{hgri} in the \emph{proof} of
Lemma~\ref{lem:V-continuity}, together with the variance continuity
in its \emph{statement}, permits a choice $0<r<\mu_\star/2$ such that
\begin{align}
\rho_B^t\ge \frac{\mu_\star}{2} \one_{\mathcal K}, \qquad  V(t,\mathcal N)\ge v \,\,\,\, \text{ and } \,\,\,\, v \coloneqq \frac{V_{\mathrm{cq}}(\Gamma)}{2} > 0
\label{eq:local-uniform-bounds}
\end{align}
for every distribution $t\in\mathcal U = \{P\in\mathcal P(\cX):\|P-P^\star\|_1<r\}$.

\emph{Classical likelihoods and their moments.}
Write the spectral decompositions of \(\rho_B^x\) and \(\rho_B^t\) on \(\mathcal K\) as follows: 
\begin{align*}
\rho_B^x=\sum_{a=1}^d r_{a|x}|e_{a|x}\rangle\langle e_{a|x}|,
\qquad  \rho_B^t=\sum_{b=1}^d s_{b|t}|f_{b|t}\rangle\langle f_{b|t}|.
\end{align*}
Note that $\{r_{a|x} \}_{a}$ are the eigenvalues of the density operator $\rho_B^x$ hence $0 \leq r_{a|x} \leq 1$ and $\sum_{a} r_{a|x} = 1$, and the same applies to $\{s_{b|t} \}_b$ for the density operator $\rho_B^t$. For $t \in \mathcal{U}$, \eqref{eq:local-uniform-bounds} implies that $s_{b|t} \geq \frac{\mu_\star}{2}$ for all $b =1, \ldots, d$.  

Define the Nussbaum--Szko\l{}a distributions
\begin{align}
  P_{x,t}(a,b)&=r_{a|x}|\langle e_{a|x}|f_{b|t}\rangle|^2,\\
  Q_{x,t}(a,b)&=s_{b|t}|\langle e_{a|x}|f_{b|t}\rangle|^2.
\end{align}
The log-likelihood is
$L_{x,t}(a, b)\coloneqq \log r_{a|x}-\log s_{b|t}$.
Only outcomes with $P_{x,t}(a,b)>0$ enter expectations; hence
$r_{a|x}>0$ on all relevant outcomes.
Direct expansion, or \cite[Lemma~3]{Li2014}, gives
$\mathbb E L_{x,t}=D(\rho_B^x\|\rho_B^t)$ and
$\operatorname{Var}(L_{x,t})=V(\rho_B^x\|\rho_B^t)$, where $(A, B) \sim P_{x, t}$.  

Since the collection of channel output states $\{\rho_B^x \}_{x \in \mathcal{X}}$ is finite, $r_0\coloneqq \min\{r_{a|x}:x\in\cX,\ r_{a|x}>0\}>0$.
Set $M\coloneqq \log(1/r_0)+\log(2/\mu_\star)$.
Then $|L_{x,t}|\le M$ and
$|L_{x,t}-\mathbb E L_{x,t}|\le2M$ for $P_{x,t}$-a.e. $(a, b)$, so
\begin{align}
\mathbb E|L_{x,t}-\mathbb E L_{x,t}|^3 \le8M^3,
\qquad v \le V(t,\mathcal N)&\le M^2,
\label{eq:uniform-likelihood-moments}
\end{align}
uniformly for $x\in\cX$ and $t\in\mathcal U$.

For $x^n\in \mathcal{T}_t$, let $L_i \stackrel{d}{=} L_{x_i, t}$ and let $L_i$'s be independent, and set $S_{n,t}\coloneqq \sum_iL_i$.
Its mean and variance are
$m_{n,t}\coloneqq nI(t,\mathcal N)$ and $s_{n,t}^2\coloneqq nV(t,\mathcal N)$,
since $x$ occurs exactly $nt(x)$ times.
The Berry--Esseen theorem for independent, not necessarily
identically distributed summands gives
\begin{align}
\sup_{z\in\mathbb R}
\left|\Pr\left\{\frac{S_{n,t}-m_{n,t}}{s_{n,t}}\le z\right\}
-\Phi(z)\right|
&\le C_{\mathrm{BE}}
\frac{\sum_i\mathbb E|L_i-\mathbb E L_i|^3}
     {(nV(t,\mathcal N))^{3/2}}
\notag\\
&\le \frac{B}{\sqrt n},
\qquad B\coloneqq \frac{8C_{\mathrm{BE}}M^3}{v^{3/2}}.
\label{eq:explicit-uniform-be}
\end{align}
Here $C_{\mathrm{BE}}$ is a universal constant.
Importantly, $B$ is independent of $n$, $t \in \mathcal{U}$, and $x^n \in \mathcal{T}_t$. 

\emph{Comparing quantum testing with classical quantiles.}
For probability distributions $P,Q$ with
$\supp(P)\subseteq\supp(Q)$ and $\alpha \in (0, 1)$, we define the $\alpha$-information-spectrum divergence as 
\begin{align}
D_s^\alpha(P\|Q)
&\coloneqq \sup\left\{R\in\mathbb R:
\Pr_{Z\sim P}\left\{\log\frac{P(Z)}{Q(Z)}\le R\right\}
\le\alpha\right\}.
\label{eq:classical-information-spectrum}
\end{align}
For a state $\sigma$, let $\nu(\sigma)$ count its distinct positive
eigenvalues. A straightforward implication of 
\cite[Theorem~14, (27)--(28)]{TomamichelHayashi2013},
expressed with natural logarithms, states that
\begin{align}
D_h^\epsilon(\rho\|\sigma)
&\ge D_s^{\epsilon-\delta}(P\|Q)-\log\nu(\sigma)+\log\delta,
\label{eq:ns-comparison-lower}\\
D_h^\epsilon(\rho\|\sigma)
&\le D_s^{\epsilon+\delta}(P\|Q)
+\log\frac{2^8(\epsilon+\delta)\nu(\sigma)}
               {\delta^4(1-\epsilon-\delta)}
\label{eq:ns-comparison-upper}
\end{align}
whenever $\supp(\rho)\subseteq\supp(\sigma)$ and
$0<\delta<\min\{\epsilon,1-\epsilon\}$; here $P,Q$ are the
Nussbaum--Szko\l{}a pair for $\rho,\sigma$. Note that \eqref{eq:ns-comparison-lower}--\eqref{eq:ns-comparison-upper} are one-shot inequalities: they apply to an arbitrary pair $\rho$ and $\sigma$.

For our product pair $\rho_B^{x^n} = \rho_B^{x_1} \otimes \cdots \otimes \rho_B^{x_n}$ and $(\rho_B^t)^{\otimes n}$, we choose product eigenbases. The corresponding Nussbaum--Szko\l{}a pair  is $P_{n,t}\coloneqq \bigotimes_i P_{x_i,t}$ and
$Q_{n,t}\coloneqq \bigotimes_i Q_{x_i,t}$, whose log-likelihood ratio is $S_{n,t}$.

Let $d_t\coloneqq \operatorname{rank}(\rho_B^t)\le d$, and let $s_{1|t}, \ldots, s_{d_t|t} > 0$ denote the positive eigenvalues of $\rho_B^t$ listed with multiplicity. The positive eigenvalues of $(\rho_B^t)^{\otimes n}$ are of the form 
\begin{align}
    \prod_{j=1}^{d_t} s_{j|t}^{k_j}, 
\end{align}
where $k_1, \ldots, k_{d_t}$ are nonnegative integers satisfying $\sum_j k_j = n$. Hence the number of distinct positive eigenvalues is at most the number of such count vectors, namely
\begin{align}
\nu\bigl((\rho_B^t)^{\otimes n}\bigr)
&\le\binom{n+d-1}{d-1}\le(n+1)^d.
\label{eq:product-eigenvalue-count}
\end{align}
This bound holds for all types. In particular, the comparison penalty
$\log\nu$ in \eqref{eq:ns-comparison-lower}--\eqref{eq:ns-comparison-upper} is at most $d\log(n+1)$.

\emph{The uniform normal approximation.}
Fix any compact interval $J \subset (0, 1)$, and let $h\coloneqq \min\{\min J,1-\max J\}>0$.
Set $\eta_n\coloneqq B/\sqrt n$, $\delta_n\coloneqq 1/\sqrt n$, and
$e_n\coloneqq \eta_n+\delta_n$. Choose $n\ge2$ sufficiently large that
$e_n<h/2$; this choice is independent of $t$ and $\epsilon\in J$.

Let $F_{n,t}(z)\coloneqq \Pr\{(S_{n,t}-m_{n,t})/s_{n,t}\le z\}$.
For any $\eta_n<\alpha<1-\eta_n$, we have from the definition \eqref{eq:classical-information-spectrum}
that
\begin{align}
m_{n,t}+s_{n,t}\Phi^{-1}(\alpha-\eta_n)
&\le D_s^\alpha(P_{n,t}\|Q_{n,t}) \label{i3j}\\
&\le m_{n,t}+s_{n,t}\Phi^{-1}(\alpha+\eta_n).
\label{eq:uniform-classical-quantiles}
\end{align}

We will apply \eqref{i3j} for
$\alpha=\epsilon-\delta_n$ to \eqref{eq:ns-comparison-lower}. We will apply 
\eqref{eq:uniform-classical-quantiles} for $\alpha=\epsilon+\delta_n$ to
\eqref{eq:ns-comparison-upper}. Since $\epsilon \in J$ satisfies $h \leq \epsilon \leq 1 - h$, and since $\eta_n + \delta_n < h/2$,
both choices satisfy the hypothesis $\eta_n<\alpha<1-\eta_n$, uniformly for all $\epsilon\in J$. Now
in \eqref{eq:ns-comparison-upper}, use
$1-\epsilon-\delta_n\ge h/2$, $\epsilon+\delta_n\le1$,
and \eqref{eq:product-eigenvalue-count}.
The resulting penalty is at most
$R_{n,J}\coloneqq d\log(n+1)+2\log n+\log(2^9/h)$.
The loss in \eqref{eq:ns-comparison-lower} is at most
$d\log(n+1)+\tfrac12\log n\le R_{n,J}$.
Thus
\begin{align}
D_h^\epsilon\bigl(\rho_B^{x^n}\|(\rho_B^t)^{\otimes n}\bigr)
&\ge m_{n,t}+s_{n,t}\Phi^{-1}(\epsilon-e_n)-R_{n,J},\\
D_h^\epsilon\bigl(\rho_B^{x^n}\|(\rho_B^t)^{\otimes n}\bigr)
&\le m_{n,t}+s_{n,t}\Phi^{-1}(\epsilon+e_n)+R_{n,J}.
\label{eq:uniform-normal-sandwich}
\end{align}

The derivative $(\Phi^{-1})'(u)=1/\phiG(\Phi^{-1}(u))$ is bounded
by some $L_J<\infty$ on $[h/2,1-h/2]$.
Since $\epsilon,\epsilon\pm e_n$ belong to this interval,
the mean value theorem and $s_{n,t}\le M\sqrt n$ give us
\begin{align*}
s_{n,t}\bigl|\Phi^{-1}(\epsilon\pm e_n)-\Phi^{-1}(\epsilon)\bigr|
&\le M\sqrt n\,L_Je_n=ML_J(B+1).
\end{align*}
Therefore the error in \eqref{eq:uniform-qht-expansion} is at most
$R_{n,J}+ML_J(B+1)\le K_J\log n$, using
$\log(n+1)\le2\log n$ for $n\ge2$.
The constants and the required lower bound on $n$ depend only on
the fixed channel, $\mathcal U$, and $J$, not on $t$, $x^n$,
or the individual $\epsilon\in J$.

\emph{The bound for all types.}
For each nonempty $A\subseteq\cX$, define
$G_A\coloneqq \sum_{x\in A}\rho_B^x$ and
$\mathcal K_A\coloneqq \operatorname{span}\bigcup_{x\in A}\supp(\rho_B^x)$.
For every vector $u$, $\langle u,G_Au\rangle=0$ holds precisely
when $\rho_B^xu=0$ for every $x\in A$, since the summands are
positive semidefinite. It follows that
$\supp(G_A)=\mathcal K_A$, so $G_A|_{\mathcal K_A}$ has no
zero eigenvalues.
Since there are finitely many subsets $A$, the number
\begin{align}
    \kappa\coloneqq \min_{\varnothing\ne A\subseteq\cX}
\min\{1,\lambda_{\min}(G_A|_{\mathcal K_A})\}    
\end{align}
is strictly positive
and independent of $n$ and $t$.

For an arbitrary $n$-type $t$, set $A\coloneqq \{x:t(x)>0\}$.
The same reasoning gives $\supp(\rho_B^t)=\mathcal K_A$.
Each $t(x)$ for $x\in A$ is a positive integer multiple of $1/n$,
so
\begin{align}
\rho_B^t|_{\mathcal K_A}
&=\sum_{x\in A}t(x)\rho_B^x|_{\mathcal K_A}
\ge\frac1nG_A|_{\mathcal K_A}
\ge\frac{\kappa}{n}\one_{\mathcal K_A}.
\label{eq:all-types-eigenvalue-bound}
\end{align}
This bounds the positive eigenvalues of \(\rho_B^t\) from below by \(\kappa/n\), while those of the \(n\)-fold tensor-product state \((\rho_B^t)^{\otimes n}\) are bounded below by \((\kappa/n)^n\). The comparison penalty remains logarithmic by
\eqref{eq:product-eigenvalue-count}.

For $x\in A$, construct the classical Nussbaum--Szko\l{}a pair  $P_{x,t},Q_{x,t}$ from the restrictions
of $\rho_B^x,\rho_B^t$ to $\mathcal K_A$, and define the independent
$L_i$ and their sum $S_{n,t}$ as before.
Every positive eigenvalue of $\rho_B^x$ is at least $r_0$,
and every eigenvalue of $\rho_B^t|_{\mathcal K_A}$ is at least $\kappa/n$.
Hence, with $M_n\coloneqq \log(1/r_0)+\log(n/\kappa)$,
$|L_{x,t}|\le M_n$ almost surely. Independence now gives
\begin{align}
\mathbb E S_{n,t}
&=nI(t,\mathcal N),\notag\\
\operatorname{Var}(S_{n,t})
&=\sum_{i=1}^n\operatorname{Var}(L_i)
\le\sum_{i=1}^n\mathbb E L_i^2
\le nM_n^2.
\label{eq:all-types-second-moment}
\end{align}
No positive lower bound on this variance is needed.

Fix $\epsilon_0\in(0,1)$, set
$\delta_0\coloneqq \min\{\epsilon_0,1-\epsilon_0\}/4$ and
$\alpha_0\coloneqq \epsilon_0+\delta_0<1$, and let
$w_n\coloneqq M_n\sqrt{2n/(1-\alpha_0)}$.
Chebyshev's inequality gives
\begin{align*}
\Pr\{S_{n,t}>nI(t,\mathcal N)+w_n\}
&\le\Pr\{|S_{n,t}-\mathbb E S_{n,t}|\ge w_n\}\\
&\le\frac{\operatorname{Var}(S_{n,t})}{w_n^2}
\le\frac{1-\alpha_0}{2}.
\end{align*}
Thus $\Pr\{S_{n,t}\le nI(t,\mathcal N)+w_n\}
\ge(1+\alpha_0)/2>\alpha_0$.
By monotonicity, no larger threshold satisfies the probability
condition defining $D_s^{\alpha_0}$ in \eqref{eq:classical-information-spectrum}. Therefore
$D_s^{\alpha_0}(P_{n,t}\|Q_{n,t})\le nI(t,\mathcal N)+w_n$.

Applying \eqref{eq:ns-comparison-upper} with $\delta=\delta_0$
and then \eqref{eq:product-eigenvalue-count} proves
\eqref{eq:uniform-first-order-Dh} with
\begin{align*}
b_n&\coloneqq w_n+d\log(n+1)
+\log\frac{2^8\alpha_0}{\delta_0^4(1-\alpha_0)}.
\end{align*}
Indeed, $M_n=O(\log(n+1))$, so
$b_n=O(\sqrt n\log(n+1))$ and
$b_n/n=O(\log(n+1)/\sqrt n)\to0$.
All quantities defining $b_n$ depend only on the fixed channel,
$\epsilon_0$, and $n$, not on the type or $x^n \in \mathcal{T}_t$.

\subsection{Proof of Lemma \ref{inter_coro}}

By the definition of $k_x$ in \eqref{eq:letterwise-deficit},
\begin{align}
\sum_xP(x)D(\rho_B^x\|\rho_B^\star)
&=C(\Gamma)+\lambda g(P)-\sum_xP(x)k_x.
\label{eq:golden-averaged}
\end{align}
Applying Donald's identity~\cite{Donald_1987}, \cite[Eq. (5)]{donald}
with the average state $\rho_B^P=\sum_xP(x)\rho_B^x$ gives
\begin{align*}
\sum_xP(x)D(\rho_B^x\|\rho_B^\star)
&=\sum_xP(x)D(\rho_B^x\|\rho_B^P)
  +D(\rho_B^P\|\rho_B^\star)\\
&= I(P,\mathcal N)+D(\rho_B^P\|\rho_B^\star).
\end{align*}
Combining this identity with \eqref{eq:golden-averaged} proves
\eqref{eq:exact-supporting-deficit}. Since $k_x\ge0$ for every $x$,
\eqref{eq:holevo-upper-bound-strong} follows as well.

\subsection{Proof of Lemma \ref{lem:quantitative-stability}}

Fix an arbitrary ordering $x_1,\ldots,x_m$ of the elements of the set $\mathcal X$. Let $h=(h_1,\ldots,h_m)\in\mathbb R^m$, with
$h_i$ corresponding to $x_i$ and $\|h\|_1=\sum_{i=1}^m |h_i|$.
Recall that $P^\star$ has cost $\Gamma$, $k_x\ge0$, and
$P^\star(x)k_x=0$ by Proposition~\ref{prop:golden}.
Define
\begin{equation}
 S\coloneqq\left\{h\in\mathbb R^m:
 \sum_{i=1}^m h_i=0,\quad\|h\|_1=1,\quad
 h_i\ge0\text{ if }P^\star(x_i)=0\right\},
\end{equation}
and
\begin{equation}
 f(h)\coloneqq
 \left\|\sum_{i=1}^m  h_i\rho_B^{x_i}\right\|_1
 +\left|\sum_{i=1}^m h_i c(x_i)\right|
 +\left|\sum_{i=1}^m h_i k_{x_i}\right|.
\end{equation}
We first show that \(f(h)>0\) for every \(h\in S\). Suppose, for contradiction, that there exists \(h\in S\) such that \(f(h)=  0\). Since all three terms of \(f(h)\) are nonnegative, they must all vanish. Define
$Q(x_i)=P^\star(x_i)+s h_i$ for sufficiently small $s>0$.
This is a distribution: its entries sum to one, and negative $h_i$
occur only where $P^\star(x_i)>0$, so a small step preserves
nonnegativity. Since all three terms of $f(h)$ vanish,
\[
 g(Q)=0,\qquad \rho_B^Q=\rho_B^\star,\qquad
 \sum_{i=1}^m Q(x_i)k_{x_i}=0.
\]
Equation~\eqref{eq:exact-supporting-deficit} and the definition of $F$ give
\[
 C(\Gamma)-I(Q,\mathcal N)=F(Q) = 0.
\]
Thus $Q\ne P^\star$ is another feasible optimizer, contradicting
uniqueness under Assumption~\ref{ass:regular}.

The set $S$ is compact because it is closed and bounded in
$\mathbb R^m$. Hence the continuous, strictly positive function $f$
attains a minimum $\delta>0$ on $S$.
For $P\ne P^\star$, let $d=\|P-P^\star\|_1$ and
$h_i=(P(x_i)-P^\star(x_i))/d$. Then $h\in S$, and direct substitution gives
\begin{equation}
 d\,\delta \le d \,f(h)
 =\|\rho_B^P-\rho_B^\star\|_1+|g(P)|+q(P),
 \qquad q(P)\coloneqq\sum_iP(x_i)k_{x_i}.
 \label{eq:stability-normalized-bound}
\end{equation}
Quantum Pinsker's inequality~\cite[Theorem~11.9.1]{WildeBook} expressed with natural logarithm states that
$D(\rho\|\sigma)\ge\tfrac12\|\rho-\sigma\|_1^2$. Since $F(P)=D(\rho_B^P\|\rho_B^\star)+q(P)$, it follows that
$\|\rho_B^P-\rho_B^\star\|_1\le\sqrt{2F(P)}$.
Also, $q(P)$ is an average of numbers between zero and
$k_{\max}\coloneqq\max_i k_{x_i}$, so $0\le q(P)\le k_{\max}$.
Multiplication by the nonnegative number $q(P)$ yields
\[
 q(P)^2\le k_{\max}q(P)\le k_{\max}F(P),
 \qquad q(P)\le\sqrt{k_{\max}F(P)}.
\]
Substituting both bounds into~\eqref{eq:stability-normalized-bound} and recalling that $d=\|P-P^\star\|_1$ give us 
\[
 \|P-P^\star\|_1
 \le\frac{(\sqrt2+\sqrt{k_{\max}})\sqrt{F(P)}+|g(P)|}{\delta}
 \le K\bigl(\sqrt{F(P)}+|g(P)|\bigr),
\]
where $K=(\sqrt2+\sqrt{k_{\max}})/\delta$.
The case $P=P^\star$ is immediate.

\subsection{Proof of Proposition \ref{prop:bayes-tests}}

The operator bounds $0\le\Lambda_{x^n}\le\one$ for every $x^n$ follow because $\Lambda_{x^n}$ is a convex combination of POVM elements and
\begin{equation}
  \sum_mQ_m=\one.
\end{equation}
For \eqref{eq:bayes-success}, we substitute the posterior definition:
\begin{align}
&\sum_{x^n}p_{X^n}(x^n)
\operatorname{Tr}[\Lambda_{x^n}\rho_B^{x^n}]\notag\\
&=\sum_{x^n}p_{X^n}(x^n)
\sum_mp(m|x^n)\operatorname{Tr}[Q_m\rho_B^{x^n}]\notag\\
&=\frac1M\sum_m\sum_{x^n}
 p_{X^n|M_0}(x^n|m)\operatorname{Tr}[Q_m\rho_B^{x^n}]\notag\\
&=1-\bar P_{\mathrm e}.
\end{align}
Likewise,
\begin{align}
&\sum_{x^n}p_{X^n}(x^n)
\operatorname{Tr}[\Lambda_{x^n}\sigma_{B^n}]\notag\\
&=\frac1M\sum_m\sum_{x^n}
 p_{X^n|M_0}(x^n|m)\operatorname{Tr}[Q_m\sigma_{B^n}]\notag\\
&=\frac1M\sum_m\operatorname{Tr}[Q_m\sigma_{B^n}]\notag\\
&=\frac1M\operatorname{Tr}[\sigma_{B^n}]\notag\\
&=\frac1M.
\end{align}

\subsection{Proof of Lemma \ref{lem:test-component}}

We fix $n\ge2$, a sequence $x^n$ of type $t$, and a test
$0\le Q\le\one$. For brevity, we denote the two states by
$\rho\coloneqq\rho_B^{x^n}$ and
$\sigma\coloneqq(\rho_B^t)^{\otimes n}$. The error probability we
wish to bound and the assumed acceptance bound are
\[
 \varepsilon_Q\coloneqq1-\Tr[Q\rho],
 \qquad \beta_Q\coloneqq\Tr[Q\sigma]\le\exp(-L_n).
\]

Let the spectral decompositions of $\rho$ and $\sigma$ be denoted as 
\[
\rho=\sum_a r_a|u_a\rangle\langle u_a|,
\qquad
\sigma=\sum_b s_b|v_b\rangle\langle v_b|.
\]
Then $S_{n, t} = \log r_A - \log s_B$, where $(A, B) \sim P$ and $P(a, b) = r_a|\langle u_a|v_b\rangle|^2$. Thus, for every real $R$, we have
\[
 \Prb\{S_{n,t}\le R\}
 =\sum_{(a,b)\in\mathcal A_R}r_a|\langle u_a|v_b\rangle|^2,
 \qquad
 \mathcal A_R\coloneqq\{(a,b):r_a\le\exp(R)s_b\}.
\]
We insert
$\one=(\one-Q)+Q$ between the eigenvectors and use the triangle
inequality for the Euclidean norm to obtain
\begin{align*}
 \sqrt{\Prb\{S_{n,t}\le R\}}
 &\le
 \left(\sum_{(a,b)\in\mathcal A_R}
 r_a|\langle u_a|(\one-Q)|v_b\rangle|^2\right)^{1/2}\\
 &\quad+
 \left(\sum_{(a,b)\in\mathcal A_R}
 r_a|\langle u_a|Q|v_b\rangle|^2\right)^{1/2}\\
 &\le\sqrt{\Tr[\rho(\one-Q)^2]}
       +\exp(R/2)\sqrt{\Tr[\sigma Q^2]}\\
 &\le\sqrt{\varepsilon_Q}+\sqrt{\exp(R)\beta_Q}.
\end{align*}
For the second inequality above, we used $r_a\le\exp(R)s_b$ in the
second sum, extended both sums to all pairs $(a,b)$, and used
completeness of the eigenbases. The last inequality follows from
$(\one-Q)^2\le\one-Q$ and $Q^2\le Q$; no commutation is required.

We now take $R=L_n-4\log(n+1)$. Since
$\beta_Q\le\exp(-L_n)$ and $0\le\varepsilon_Q\le1$, squaring the
preceding bound gives
\begin{align*}
 \Prb\{S_{n,t}\le L_n-4\log(n+1)\}
 &\le\bigl(\sqrt{\varepsilon_Q}+(n+1)^{-2}\bigr)^2\\
 &\le\varepsilon_Q+\frac{2}{(n+1)^2}+\frac{1}{(n+1)^4}
 \le\varepsilon_Q+3n^{-2}.
\end{align*}
Rearranging proves \eqref{eq:quantitative-test-cdf} with $K_1=4$. 

For \eqref{eq:test-error-local}, we invoke the uniform Berry–Esseen bound for \(S_{n,t}\) as given in \eqref{eq:explicit-uniform-be} in the proof of Proposition~\ref{prop:uniform-qht}. It states that there exist a
neighborhood $\mathcal U$ of $P^\star$ and a constant $B<\infty$
such that $V(t,\mathcal N)\ge\tfrac12\cqV(\Gamma)>0$ for
$t\in\mathcal U$ and
\begin{equation}
 \sup_{R\in\mathbb R}
 \left|\Prb\{S_{n,t}\le R\}
 -\PhiG\!\left(\frac{R-nI(t,\mathcal N)}
                     {\sqrt{nV(t,\mathcal N)}}\right)\right|
 \le\frac{B}{\sqrt n}. \label{5460yjdh} 
\end{equation}
Here $B$ is independent of $n$, $t\in\mathcal U$, and
$x^n\in\mathcal T_t$; the estimate follows from the mean
$nI(t,\mathcal N)$, variance $nV(t,\mathcal N)$, and the uniformly
bounded third absolute centered moments of the independent summands.
Combining \eqref{5460yjdh} at $R=L_n-4\log(n+1)$ with the preceding
bound \eqref{eq:quantitative-test-cdf}, we obtain
\[
 \varepsilon_Q\ge
 \PhiG\!\left(
 \frac{L_n-nI(t,\mathcal N)-4\log(n+1)}
      {\sqrt{nV(t,\mathcal N)}}\right)-\frac{B+3}{\sqrt n},
\]
where we used $3n^{-2}\le3/\sqrt n$. Thus we may take $K_2=B+3$.
Both estimates hold at every real threshold, so the constants are
independent of $L_n$.

\subsection{Proof of Lemma \ref{lem:type-average-domination}}

We first expand the product average as
\begin{equation}
  (\rho_B^t)^{\otimes N}
  =\sum_{x^N}t^N(x^N)\rho_B^{x^N}.
\end{equation}
For $x^N\in\mathcal{T}_t$, the product probability $t^N(x^N)$ is constant over the type class.  Therefore the contribution from $\mathcal{T}_t$ is
\begin{equation}
  \sum_{x^N\in\mathcal{T}_t}t^N(x^N)\rho_B^{x^N}
  =t^N(\mathcal{T}_t)\bar\rho_{B^N}^t.
\end{equation}
All other terms are positive semidefinite, so
\begin{equation}
  (\rho_B^t)^{\otimes N}
  \ge t^N(\mathcal{T}_t)\bar\rho_{B^N}^t. \label{9,ygnwj}
\end{equation}
Substituting the standard type-class probability bound \cite[Theorem 11.1.4]{cover_thomas2006},
\begin{equation}
  t^N(\mathcal{T}_t)\ge(N+1)^{-|\cX|},
\end{equation}
into \eqref{9,ygnwj} proves \eqref{eq:type-average-domination}.

\subsection{Proof of Proposition \ref{prop:cc-achievability}}

Choose a sufficiently small neighborhood $\mathcal U$ of $P^\star$
on which Proposition~\ref{prop:uniform-qht} applies, and fix a compact
interval $J\subset(0,1)$. For $\varepsilon\in J$, set
$\eta=N^{-1/2}$. For all sufficiently large $N$, the error parameters
$\varepsilon-\eta$ lie in a fixed compact subinterval of $(0,1)$.
Let $t\in\mathcal U$ be an $N$-type.
Consider the restricted super-channel whose classical input alphabet is the type class $\mathcal{T}_{t}$ and whose output on input $x^N$ is $\rho_B^{x^N}$. Equip $\mathcal{T}_{t}$ with the uniform input distribution. For this choice of input distribution, the induced joint c--q state and its marginals are
\begin{equation}
  \omega_{X^N B^N}^{t}
  =
  \frac{1}{|\mathcal{T}_{t}|}
  \sum_{x^N \in \mathcal{T}_{t}}
  |x^N\rangle\!\langle x^N|
  \otimes
  \rho_B^{x^N},
\end{equation}
\begin{equation}
  \omega_{X^N}^{t}
  =
  \frac{1}{|\mathcal{T}_{t}|}
  \sum_{x^N \in \mathcal{T}_{t}}
  |x^N\rangle\!\langle x^N|,
  \qquad
  \bar{\rho}_{B^N}^{t}
  =
  \frac{1}{|\mathcal{T}_{t}|}
  \sum_{x^N \in \mathcal{T}_{t}}
  \rho_B^{x^N}.
\end{equation}
By applying the one-shot c--q coding achievability bound of Cheng
\cite[Proposition~2]{PRXQuantum.4.040330}, we obtain an $(N,M)$ code with average error probability at most $\varepsilon$ and 
\begin{equation}
  \log M
  \ge
  D_h^{\varepsilon-\eta}
  \!\left(
    \omega_{X^N B^N}^{t}
    \middle\|
    \omega_{X^N}^{t}
    \otimes
    \bar{\rho}_{B^N}^{t}
  \right)
  -
  \log\frac{1}{\eta}.
  \label{eq:Cheng-bound}
\end{equation}

Next, we replace the type-class average output $\bar\rho_{B^N}^{t}$ by a product state. By Lemma~\ref{lem:type-average-domination},
\begin{equation}
  \bar\rho_{B^N}^{t}
  \le\kappa_N(\rho_B^{t})^{\otimes N},
  \qquad
  \kappa_N=(N+1)^{|\cX|}. \label{1b.}
\end{equation}
Recall the fact that if $\sigma\le\kappa\tau$, then for every test $Q$,
\begin{equation}
  \operatorname{Tr}[Q\sigma]\le\kappa\operatorname{Tr}[Q\tau],
\end{equation}
so
\begin{equation}
  D_h^\epsilon(\rho\|\sigma)
  \ge D_h^\epsilon(\rho\|\tau)-\log\kappa. \label{85v}
\end{equation}
We now apply \eqref{85v} with $\epsilon = \varepsilon - \eta$, $\kappa = \kappa_N$,
\begin{align}
    \rho &= \omega_{X^NB^N}^{t},\\
    \sigma &= \omega_{X^N}^{t}\otimes\bar\rho_{B^N}^{t},\\
    \tau &= \omega_{X^N}^{t}\otimes(\rho_B^{t})^{\otimes N}.
\end{align}
The fact that 
\begin{align}
    \omega_{X^N}^{t}\otimes\bar\rho_{B^N}^{t} \leq \kappa_N \, \omega_{X^N}^{t}\otimes(\rho_B^{t})^{\otimes N}
\end{align}
follows from \eqref{1b.}. Hence, we have 
\begin{align}
&D_h^{\varepsilon-\eta}
  \!\left(
    \omega_{X^NB^N}^{t}
    \middle\|
    \omega_{X^N}^{t}\otimes\bar\rho_{B^N}^{t}
  \right)\notag\\
&\ge
D_h^{\varepsilon-\eta}
  \!\left(
    \omega_{X^NB^N}^{t}
    \middle\|
    \omega_{X^N}^{t}\otimes(\rho_B^{t})^{\otimes N}
  \right)
-|\cX|\log(N+1).
\label{eq:replace-type-average}
\end{align}

Next, we relate the hypothesis-testing divergence $D_h^{\varepsilon-\eta}
  \!\left(
    \omega_{X^NB^N}^{t}
    \middle\|
    \omega_{X^N}^{t}\otimes(\rho_B^{t})^{\otimes N}
  \right)$ of the joint classical–quantum state to that of a single product-state pair $D_h^{\varepsilon-\eta}(\rho_B^{x_0^N}\|(\rho_B^{t})^{\otimes N})$. 
  
  Choose a representative $x_0^N\in\mathcal{T}_{t}$ and let $Q_0$ be an optimal binary test for
\begin{equation}
  D_h^{\varepsilon-\eta}(\rho_B^{x_0^N}\|(\rho_B^{t})^{\otimes N}).
\end{equation}
For every $x^N\in\mathcal{T}_{t}$ there is a coordinate permutation $\pi$ carrying $x_0^N$ to $x^N$.  Let $U_\pi$ be the corresponding unitary operator on $B^N$ and set
\begin{equation}
  Q_{x^N}=U_\pi Q_0U_\pi^\dagger.
\end{equation}
Then
\begin{align}
  \operatorname{Tr}[Q_{x^N}\rho_B^{x^N}]&=\operatorname{Tr}[Q_0\rho_B^{x_0^N}],\\
  \operatorname{Tr}[Q_{x^N}(\rho_B^{t})^{\otimes N}]&=\operatorname{Tr}[Q_0(\rho_B^{t})^{\otimes N}],
\end{align}
because $(\rho_B^{t})^{\otimes N}$ is permutation invariant. On the other hand, the block-diagonal test
\begin{equation}
  Q_{X^NB^N}
  =\sum_{x^N\in\mathcal{T}_{t}}|x^N\rangle\!\langle x^N|\otimes Q_{x^N}
\end{equation}
satisfies
\begin{align*}
  \operatorname{Tr}[Q_{X^NB^N} \,\omega_{X^NB^N}^{t}]
  &=
  \frac{1}{|\mathcal{T}_{t}|}
  \sum_{x^N\in\mathcal{T}_{t}}
  \operatorname{Tr}[Q_{x^N}\rho_B^{x^N}]\\
  &=
  \operatorname{Tr}[Q_0\rho_B^{x_0^N}]
  \ge 1-(\varepsilon-\eta),
\end{align*}
and is therefore a feasible test in $D_h^{\varepsilon-\eta}
  \!\left(
    \omega_{X^NB^N}^{t}
    \middle\|
    \omega_{X^N}^{t}\otimes(\rho_B^{t})^{\otimes N}
  \right)$. Moreover,
\begin{align*}
  &\operatorname{Tr}\!\left[
    Q_{X^NB^N}
    \bigl(\omega_{X^N}^{t}\otimes(\rho_B^{t})^{\otimes N}\bigr)
  \right]\\
  &\qquad=
  \frac{1}{|\mathcal{T}_{t}|}
  \sum_{x^N\in\mathcal{T}_{t}}
  \operatorname{Tr}[Q_{x^N}(\rho_B^{t})^{\otimes N}]\\
  &\qquad=
  \operatorname{Tr}[Q_0(\rho_B^{t})^{\otimes N}].
\end{align*}
Hence, by the definition of hypothesis-testing divergence and the optimality of $Q_0$ for $D_h^{\varepsilon-\eta}(\rho_B^{x_0^N}\|(\rho_B^{t})^{\otimes N})$,
\begin{align}
&D_h^{\varepsilon-\eta}
  \!\left(
    \omega_{X^NB^N}^{t}
    \middle\|
    \omega_{X^N}^{t}\otimes(\rho_B^{t})^{\otimes N}
  \right)\notag\\
&\ge
-\log \operatorname{Tr}[Q_0(\rho_B^{t})^{\otimes N}]
=
D_h^{\varepsilon-\eta}
(\rho_B^{x_0^N}\|(\rho_B^{t})^{\otimes N}).
\label{eq:block-test-lower}
\end{align}

Then Proposition~\ref{prop:uniform-qht} yields, uniformly over these
$t$ and $\varepsilon$,
\begin{align}
D_h^{\varepsilon-\eta}
(\rho_B^{x_0^N}\|(\rho_B^t)^{\otimes N})
&=NI(t,\mathcal{N})
+\sqrt{NV(t,\mathcal{N})}\,
\PhiG^{-1}(\varepsilon-\eta)
+O(\log N).
\label{eq:cc-qht-expansion}
\end{align}
The derivative of $\PhiG^{-1}$ is bounded on a fixed compact
subinterval containing all these error parameters. Hence
$\PhiG^{-1}(\varepsilon-\eta)
=\PhiG^{-1}(\varepsilon)+O(N^{-1/2})$ uniformly over
$\varepsilon\in J$. Also, $V(t,\mathcal N)$ is uniformly bounded
on $\mathcal U$ by Lemma~\ref{lem:V-continuity}.
Combining \eqref{eq:Cheng-bound}, \eqref{eq:replace-type-average},
\eqref{eq:block-test-lower}, and \eqref{eq:cc-qht-expansion}, and
using $\log(1/\eta)=\tfrac12\log N$, we obtain a
constant-composition $(N,M)$ code with average error at most
$\varepsilon$ and
\begin{equation}
 \log M
 \ge NI(t,\mathcal N)
     +\sqrt{NV(t,\mathcal N)}\,\PhiG^{-1}(\varepsilon)
     -O(\log N),
 \label{eq:cc-lower-size}
\end{equation}
where the implicit constant is uniform over $t\in\mathcal U$ and
$\varepsilon\in J$. Increasing this constant if necessary absorbs
integer rounding and proves \eqref{eq:cc-quantitative}.

To obtain the asymptotic assertion, let $t_N$ and $M_N$ satisfy
\eqref{eq:cc-rate-normalization}, and fix
$\epsilon_1\in(\PhiG(z),1)$. Applying
\eqref{eq:cc-quantitative} with $\varepsilon=\epsilon_1$ gives
codes of size $M$ and average error at most $\epsilon_1$ such that
\[
\begin{aligned}
 \log M-\log M_N
 \ge {}&\sqrt{NV(t_N,\mathcal N)}
       \bigl(\PhiG^{-1}(\epsilon_1)-z+o(1)\bigr)-O(\log N).
\end{aligned}
\]
By Lemma~\ref{lem:V-continuity} and Assumption~\ref{ass4b},
$V(t_N,\mathcal N)\to\cqV(\Gamma)>0$. Since
$\PhiG^{-1}(\epsilon_1)>z$, the right-hand side is positive for
all sufficiently large $N$. Retaining the $M_N$ messages with
smallest conditional error therefore gives a code of exactly
$M_N$ messages and no larger average error than $\epsilon_1$.
The POVM elements corresponding to the discarded messages may be
added to any one retained decoder element, which can only improve
that message's decoding success probability. Since
$\epsilon_1>\PhiG(z)$ was arbitrary, \eqref{eq:cc-error-bound}
follows.

\subsection{Proof of Lemma \ref{lem:local-cost-path}}

Recall the definition of $k_x$ in \eqref{eq:letterwise-deficit} where $k_x \geq 0$. Let
$\mathcal A\coloneqq\{x:k_x=0\}$.
Proposition~\ref{prop:golden} gives
$\supp(P^\star)\subseteq\mathcal A$. We claim that
\begin{equation}
 \min_{x\in\mathcal A}c(x)<\Gamma<\max_{x\in\mathcal A}c(x).
 \label{eq:active-costs-straddle}
\end{equation}
Suppose, to the contrary, that $c(x)\ge\Gamma$ for every
$x\in\mathcal A$. Then consider  
\begin{equation}
 k_x+\eta(c(x)-\Gamma)   \label{38ghfghh}
\end{equation}
where $\eta > 0$. For $x \in \mathcal{A}$, \eqref{38ghfghh} is nonnegative by assumption. For $x \notin \mathcal{A}$, we have $k_x > 0$. Since $\mathcal{X}$ is finite, $c(x)$ is uniformly bounded so that for sufficiently small $\eta > 0$, \eqref{38ghfghh} is again nonnegative. We then obtain that for some $\eta > 0$, $k_x+\eta(c(x)-\Gamma) \geq 0$ for all $x$ which we can rewrite by substituting the definition of $k_x$ as 
\begin{align}
  C(\Gamma)+ (\lambda + \eta )(c(x)-\Gamma) \geq D(\rho_B^x\|\rho_B^\star). 
\end{align}
This in turn implies that 
\begin{align}
  C(\Gamma)+ (\lambda + \eta )( \mathbb{E}_P[c(X)]-\Gamma) &\geq \sum_x P(x) D(\rho_B^x\|\rho_B^\star)\\
  &= I(P,\mathcal N)+D(\rho_B^P\|\rho_B^\star)\\
  &\geq I(P,\mathcal N)\label{,mu,ml} 
\end{align}
for any distribution $P$, where the equality above follows by Donald's identity ~\cite{Donald_1987}, \cite[Eq. (5)]{donald}. Then \eqref{,mu,ml} implies that $C(\gamma) \leq C(\Gamma) + (\lambda + \eta) (\gamma - \Gamma)$
for any feasible $\gamma \geq \Gamma_0$. Then for $\gamma < \Gamma$, we obtain 
\[
\frac{C(\gamma)-C(\Gamma)}{\gamma-\Gamma}\ge\lambda+\eta.
\]
Letting \(\gamma\uparrow\Gamma\) and using differentiability, we obtain
$C'(\Gamma)\ge\lambda+\eta.$ But \(C'(\Gamma)=\lambda\) so this argument contradicts  the differentiability of $C(\Gamma)$ in Assumption \ref{ass3b}. This proves the first inequality in \eqref{eq:active-costs-straddle}.  Similarly, if
$c(x)\le\Gamma$ for every $x\in\mathcal A$, we can use a similar argument as above with $-\eta$ in place of $+\eta$ and $\eta > 0$ sufficiently small to obtain
$C'(\Gamma)\le\lambda-\eta$, which again contradicts the differentiability of $C(\Gamma)$. 
This proves \eqref{eq:active-costs-straddle}.

By \eqref{eq:active-costs-straddle}, we can choose
$x_-,x_+\in\mathcal A$ such that
$c(x_-)<\Gamma<c(x_+)$. For $\gamma$ sufficiently close
to $\Gamma$, let $x_\gamma=x_+$ if $\gamma\ge\Gamma$ and
$x_\gamma=x_-$ otherwise. We define
\[
 P_\gamma=(1-\alpha_\gamma)P^\star+\alpha_\gamma\delta_{x_\gamma},
 \qquad
 \alpha_\gamma=\frac{\gamma-\Gamma}{c(x_\gamma)-\Gamma}.
\]
Since $\gamma-\Gamma$ and $c(x_\gamma)-\Gamma$ have the same
sign, we have $\alpha_\gamma\ge0$. Moreover, by restricting
$\gamma$ to a sufficiently small neighborhood of $\Gamma$,
we ensure that $\alpha_\gamma\le1$. Thus $P_\gamma$ is a
probability distribution. Using
$\mathbb E_{P^\star}[c(X)]=\Gamma$, we obtain
\begin{align*}
 \mathbb E_{P_\gamma}[c(X)]
 &=\Gamma+\alpha_\gamma(c(x_\gamma)-\Gamma)=\gamma,\\
 \|P_\gamma-P^\star\|_1
 &=\alpha_\gamma\|\delta_{x_\gamma}-P^\star\|_1\\
 &\le 2\alpha_\gamma=O(|\gamma-\Gamma|).
\end{align*}
This proves \eqref{eq:local-path-cost}.

Since both $P^\star$ and $\delta_{x_\gamma}$ are supported
on $\mathcal A$, the same holds for $P_\gamma$.
Consequently, the supporting-line identity
\eqref{eq:exact-supporting-deficit} gives
\[
 I(P_\gamma,\mathcal N)
 =C(\Gamma)+\lambda(\gamma-\Gamma)
 -D(\rho_B^{P_\gamma}\|\rho_B^\star).
\]
To bound the relative entropy term above, let $\mathcal K=\supp(\rho_B^\star)$,
let $A_P$ be the restriction of $\rho_B^P$ to $\mathcal K$, and set
$A_\star=A_{P^\star}$ and $\mu_\star=\lambda_{\min}(A_\star)>0$,
as in the proof of Lemma~\ref{lem:V-continuity}.
By \eqref{eq:local-path-cost}, we may restrict $\gamma$ to a smaller
neighborhood of $\Gamma$ so that $P_\gamma$ belongs to the neighborhood
$\mathcal U$ used in that proof. Then \eqref{hgri} ensures that
$A_{P_\gamma}$ and $A_\star$ are positive definite on $\mathcal K$.
Moreover, writing $A_x$ for the restriction of $\rho_B^x$ to
$\mathcal K$, we have
\[
 \|A_{P_\gamma}-A_\star\|_1
 \le \sum_x|P_\gamma(x)-P^\star(x)|\,\|A_x\|_1
 =\|P_\gamma-P^\star\|_1,
\]
since $\|A_x\|_1=1$ by Proposition~\ref{prop:golden}.
Nonnegativity of relative entropy and the trace H\"older inequality give
\begin{align*}
0\le D(\rho_B^{P_\gamma}\|\rho_B^\star)
&=D(A_{P_\gamma}\|A_\star)\\
&\le D(A_{P_\gamma}\|A_\star)+D(A_\star\|A_{P_\gamma})\\
&=\operatorname{Tr}_{\mathcal K}
  \bigl[(A_{P_\gamma}-A_\star)
        (\log A_{P_\gamma}-\log A_\star)\bigr]\\
&\le \|A_{P_\gamma}-A_\star\|_1
      \|\log A_{P_\gamma}-\log A_\star\|_\infty\\
&\le \frac{2}{\mu_\star}\|P_\gamma-P^\star\|_1^2
 \le \frac{2L^2}{\mu_\star}|\gamma-\Gamma|^2,
\end{align*}
where the last line uses \eqref{eq:local-log-lipschitz} and
\eqref{eq:local-path-cost}. The constant is independent of $\gamma$,
so substituting this bound proves \eqref{eq:local-path-information}
with a uniform remainder.

Finally, \eqref{eq:local-variance-lipschitz} and
\eqref{eq:local-path-cost} give
\[
 |V(P_\gamma,\mathcal N)-\cqV(\Gamma)|
 \le L_V\|P_\gamma-P^\star\|_1
 \le L_VL|\gamma-\Gamma|,
\]
which proves \eqref{eq:local-path-variance} uniformly over the same
neighborhood of $\Gamma$.

\subsection{Proof of Lemma \ref{lem:type-approx}}

Fix a minimum-cost letter $x_0\in\arg\min_xc(x)$. For $x\ne x_0$, set $N_x=\lfloor NP(x)\rfloor,$ and assign the remaining symbols to $x_0$:
\begin{equation}
  N_{x_0}=N-\sum_{x\ne x_0}N_x.
\end{equation}
Let $t_N(x)=N_x/N$.  For $x\ne x_0$, $t_N(x)\le P(x)$, while the excess probability is transferred to the minimum-cost symbol.  Hence \eqref{eq:type-cost-safe} holds.  Each of the $|\cX|-1$ rounded coordinates differs by less than $1/N$, and the compensating coordinate differs by their sum, proving \eqref{eq:type-l1}.

For \eqref{eq:type-I-cont}, we use 
\begin{equation}
  I(P,\mathcal{N})= H(\rho_B^P)-\sum_xP(x)H(\rho_B^x).
\end{equation}
The second term is Lipschitz in $P$, so it suffices to show 
\begin{align}
    \left | H(\rho_B^P) - H(\rho_B^{t_N}) \right | = O\left(\frac{\log N}{N} \right). \label{38tj}
\end{align}
First note that
\begin{equation}
  \delta_N \coloneqq \frac12\norm{\rho_B^{t_N}-\rho_B^P}_1
  \le\frac12\norm{t_N-P}_1
  \le\frac{|\cX|-1}{N}.
\end{equation}
By the finite-dimensional Fannes--Audenaert inequality \cite[Thm. 1]{audenaert2007sharp},
\begin{align*}
    \left | H(\rho_B^P) - H(\rho_B^{t_N}) \right |
    &\le \delta_N \log(d_B-1) + h(\delta_N),
\end{align*}
where $d_B \coloneqq  \dim \mathcal{H}_B$ and $h(u) \coloneqq  -u\log u-(1-u)\log(1-u)$. Since $\delta_N=O(N^{-1})$ and $h(u)=O(u\log(1/u))$ as $u\downarrow 0$, \eqref{38tj} follows.





\bibliographystyle{IEEEtran}
\bibliography{citations}

\end{document}